\documentclass[sigconf]{acmart}

\usepackage{multirow}
\usepackage{array}
\usepackage{graphicx} 
\usepackage{float} 
\usepackage{algorithm}
\usepackage{algpseudocode}
\usepackage{xspace}
\usepackage{graphicx}
\usepackage{etoolbox}
\usepackage{float}

\usepackage[utf8]{inputenc}
\usepackage{xcolor}
\usepackage{balance}  
\usepackage{hyperref}
\usepackage{booktabs}
\usepackage{tabularx}
\usepackage{caption}
\usepackage{mathtools}
\usepackage{url}
\usepackage{amsfonts}
\usepackage{textcomp}
\usepackage{algorithm}
\usepackage{multirow}
\usepackage{color}
\usepackage{soul}
\usepackage{subcaption}
\usepackage{enumitem}
\usepackage{array}
\usepackage{tikz}

\usepackage{pifont}
\usepackage{makecell}
\usepackage{wasysym}
\usepackage[most]{tcolorbox}

\usepackage{listings}
\usepackage{xcolor}
\definecolor{promptbg}{HTML}{F7F7F9}
\definecolor{promptrule}{HTML}{C8C8CE}

\usepackage{listings}
\usepackage{xcolor}
\definecolor{promptbg}{HTML}{F5F8FC}
\definecolor{promptframe}{HTML}{2774AE}

\lstdefinestyle{prompt}{
  basicstyle=\ttfamily\scriptsize\color{black!85},
  backgroundcolor=\color{promptbg},
  frame=single, rulecolor=\color{promptframe}, framesep=5pt,
  breaklines=true, breakindent=0pt, breakatwhitespace=true,
  columns=fullflexible, keepspaces=true,
  xleftmargin=0pt, xrightmargin=0pt,
  showstringspaces=false,
  emph={RUBRIC,SYSTEM,USER}, emphstyle=\color{promptframe}\bfseries,
  literate={—}{{---}}1
}
\newcolumntype{L}[1]{>{\raggedright\let\newline\\\arraybackslash\hspace{0pt}}m{#1}}
\newcolumntype{C}[1]{>{\centering\let\newline\\\arraybackslash\hspace{0pt}}m{#1}}
\newcolumntype{R}[1]{>{\raggedleft\let\newline\\\arraybackslash\hspace{0pt}}m{#1}}

\usepackage{xcolor}
\newcolumntype{Y}{w{c}{2.4em}}
\usepackage{soul}

\definecolor{quoteGray}{gray}{0.90}
\sethlcolor{quoteGray}

\usepackage[normalem]{ulem}
\usepackage{color}
\usepackage{xcolor}

\AtBeginDocument{%
  }

\setcopyright{acmlicensed}

\copyrightyear{2027}
\acmYear{2027}
\setcopyright{cc}
\setcctype{by}
\acmConference[CHI '27]{Proceedings of the 2027 CHI Conference on Human Factors in Computing Systems}{May 10--14, 2027}{Pittsburgh, PA, USA}
\acmBooktitle{Proceedings of the 2027 CHI Conference on Human Factors in Computing Systems (CHI '27), May 10--14, 2027, Pittsburgh, PA, USA}
\acmDOI{10.1145/3856830.3875956}
\acmISBN{979-8-4007-3071-9/2027/05}

\newcommand{\system}{\emph{PerspectEvolver}\xspace}
\newcommand{\fone}{\emph{Perspective formation}\xspace}
\newcommand{\ftwo}{\emph{Perspective-guided deliberation}\xspace}
\newcommand{\fthree}{\emph{Perspective evolution}\xspace}

\makeatletter

\newcommand{\RomanNum}[1]{\uppercase\expandafter{\romannumeral #1}}

\begin{document}




\title[\system{}: Evolving Perspectives through Multi-Agent Deliberation for Research Ideation]{\system{}: Evolving Perspectives through Multi-Agent Deliberation for Research Ideation}




\author{Youngseung `Noah' Jeon}
\email{ysj@ucla.edu}
\affiliation{%
  \institution{University of California, Los Angeles}
  \city{Los Angeles, CA}
  \country{USA}
}

\author{Kat Limqueco}
\email{katlimq@ucla.edu}
\affiliation{%
  \institution{University of California, Los Angeles}
  \city{Los Angeles, CA}
  \country{USA}
}

\author{Benjamin Garcia}
\email{btgarcia@ucla.edu}
\affiliation{%
  \institution{University of California, Los Angeles}
  \city{Los Angeles, CA}
  \country{USA}
}

\author{April Yi Wang}
\email{april.wang@inf.ethz.ch}
\affiliation{%
  \institution{ETH Zürich}
  \city{Zürich}
  \country{Switzerland}
}

\author{Xiang `Anthony' Chen}
\email{xac@ucla.edu}
\affiliation{%
  \institution{University of California, Los Angeles}
  \city{Los Angeles, CA}
  \country{USA}
}

\renewcommand{\shortauthors}{Jeon et al.}

\begin{abstract}
Research ideation involves exploring alternative ways of framing, explaining, and investigating a problem. Collaboration expands this exploration as different perspectives come together, allowing new ideas and directions to emerge. Current multi-agent systems (MAS) support ideation through diverse agent perspectives, but offer limited support for understanding how perspectives are formed, how they contribute to research ideas, and how they evolve. We present \system{}, an interactive MAS with three components: 1) Perspective Formation constructs literature-grounded perspectives; 2) Perspective-Guided Deliberation develops directions and synthesizes discussions into a working synthesis; and 3) Perspective Evolution uses these syntheses to revise perspectives, refine the investigation brief, and generate follow-up questions. In two within-subjects studies ($N = 18$) against group-chat and persona-based baselines, \system{} improved hypothesis plausibility and convergent and divergent thinking while lowering mental demand. We discuss implications for evolving perspectives throughout research ideation.
\end{abstract}

\begin{teaserfigure}
        \centering
    \includegraphics[width=0.9\textwidth]{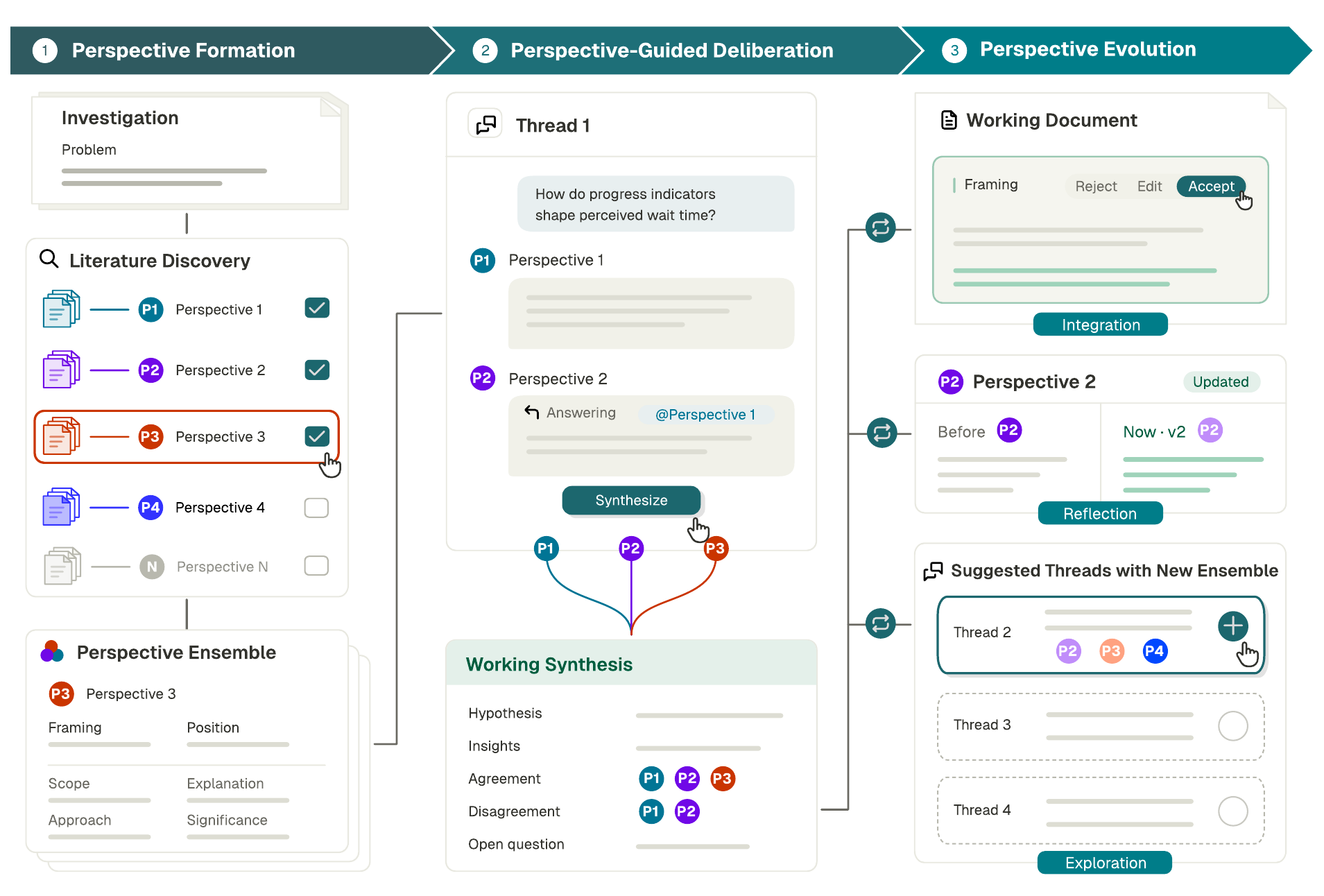}
\caption{
\system{} is a multi-agent interface that helps researchers develop hypotheses with agents whose perspectives evolve as deliberation progresses. The system supports sensemaking around the configuration and evolution of perspectives as deliberation develops through three main components: \ding{192} \fone, where each perspective is built from a cluster of papers and represented as inspectable elements; \ding{193} \ftwo, where researchers open a thread that each perspective recommends, deliberate with the agents, and synthesize what the thread settled; and \ding{194} \fthree, where the synthesis is carried in parallel into the working document (integration), elements of perspectives (reflection), and new threads (exploration), sustaining iterative deliberation.}
    \label{fig:first}
\end{teaserfigure}


\maketitle
\makeatother

\section{Introduction}
Developing a research idea requires exploring a vast hypothesis space and refining promising possibilities into hypotheses worth pursuing~\cite{popper2005logic, schickore2014scientific}. Colleagues with different perspectives broaden this exploration by exposing assumptions and introducing possibilities researchers may not consider independently~\cite{schickore2014scientific, al2020supporting, hong2004groups}. Those perspectives can also change as new distinctions, explanations, or evidence revise how researchers understand the problem and what they pursue next~\cite{klein2007data}.

LLM-based multi-agent systems increasingly support collaborative ideation by assigning agents different perspectives~\cite{liu2025personaflow, quan2026towards, liu2026perspectra, ma2026narrativeloom}. These perspectives expose researchers to alternative interpretations and can broaden the ideas considered during research ideation~\cite{liu2025personaflow, liu2026perspectra, quan2026towards, ma2026narrativeloom}.
However, prior multi-agent systems primarily support configuring diverse agent perspectives, with less support for understanding how those perspectives contribute to and change as the research direction develops~\cite{liu2025personaflow, liu2026perspectra, quan2026towards}. Researchers must reassess the developing research direction, including which perspectives remain relevant, how they have changed, and which questions warrant further investigation. Supporting this ongoing sensemaking around perspective configuration, contribution, and evolution remains a design challenge for multi-agent research tools.

To understand how researchers manage perspectives in AI-supported ideation, we conducted a formative study with six researchers using general-purpose LLMs in their existing workflows. We found three challenges: (1) distinguishing what each perspective represents, (2) understanding how each shapes the developing research direction, and (3) determining how those perspectives should change as that direction develops. Researchers had to reconstruct and update this context manually across interactions.

Building on these findings, we developed \system{} (Figure~\ref{fig:first}), an interactive multi-agent system that externalizes literature-grounded perspectives as inspectable and revisable representations. \fone organizes relevant literature into regions and forms perspectives for researchers to assemble into a perspective ensemble. \ftwo develops research directions through deliberative threads and consolidates each discussion into a working synthesis. \fthree uses these syntheses to revise perspectives and the investigation brief and generate follow-up questions.

We evaluated \system{} in two within-subjects studies with a total of 18 participants in engineering and science: 1) Study~I examines how \system{}, with its three main components working together, supports hypothesis generation; 
2) Study~II then narrows the focus to the central component, perspective evolution ({\S}\ref{sec:studyii}).
In Study I, we compared \system{} against a group-chat multi-agent baseline that retained literature retrieval, multi-agent deliberation, and hypothesis editing, but omitted structured perspective representation, attribution of each perspective's contribution, and follow-up question generation. Compared with the baseline, \system{} produced significantly greater improvements in hypothesis novelty and plausibility, as well as higher usability and lower cognitive load.

In Study~II, we compared \system{} against a persona baseline that follows the agent representation of state-of-the-art persona-based systems~\cite{liu2025personaflow, liu2026perspectra}: agents hold fixed expertise profiles instead of six-element perspectives that evolve through deliberation.
\system{} improved hypothesis plausibility, reducing cognitive load. Under \system{}, a larger share of prompts focused on developing the hypothesis rather than checking an agent's state or asking for reasons for agents' positions. Supporting sensemaking of perspective evolution therefore appears to ease mutual understanding in complex multi-agent collaboration.

Our work contributes to HCI research on multi-agent systems for scientific ideation in three ways:

\begin{itemize}

    \item \textbf{Design and implementation of \system{}.}
    We introduce an interactive multi-agent system that externalizes literature-grounded perspectives as inspectable and revisable representations. Researchers explicitly form perspectives for multiple agents, deliberate with them, and revise them as the investigation develops. 

    \item \textbf{Empirical evidence from two within-subjects studies.}
    In both studies, \system{} improved hypothesis plausibility and perceived support for divergent and convergent thinking while lowering cognitive load. Prompt analyses in the two studies suggest that externalizing perspectives across discussion rounds helped researchers understand the rounds as a connected whole and spend more prompts on advancing the hypothesis, such as exploring new directions.
    
    \item \textbf{Design implications for perspective-based multi-agent systems.}
    We identify two design implications: 1) externalizing records of past deliberation, which frees researchers to focus on judging what to pursue; and 2) evolving existing perspectives, which supports diversity without adding cognitive load.

\end{itemize}

\begin{table*}[t]
\caption{Comparison with multi-agent ideation systems along how perspectives are configured for the agents, whether each perspective's contribution to the deliberation is surfaced, and whether perspectives evolve with the deliberation. \CIRCLE~= supported; \LEFTcircle~= partial; -- = not supported.}
\label{tab:related-systems}
\small
\setlength{\tabcolsep}{4pt}
\begin{tabular}{@{}p{3.4cm}p{3.7cm}p{3.7cm}p{3.7cm}@{}}
\toprule
\textbf{System} &
\textbf{Perspective configuration}\newline\textbf{for multiple agents} &
\textbf{Perspective contribution}\newline\textbf{in deliberation} &
\textbf{Perspective evolution}\newline\textbf{with deliberation} \\
\midrule
MultiColleagues~\cite{quan2026towards}   & Role-based       & \LEFTcircle~(attribution only)          & --                      \\
CritiqueCrew~\cite{chen2026critiquecrew} & Role-based       & \LEFTcircle~(attribution only)          & --                      \\
NarrativeLoom~\cite{ma2026narrativeloom} & Role-based       & --                                      & --                      \\
PersonaFlow~\cite{liu2025personaflow}    & Domain-based     & --                                      & --                      \\
Perspectra~\cite{liu2026perspectra}      & Domain-based     & \LEFTcircle~(attribution only)          & \LEFTcircle~(implicit)  \\
\cmidrule(l{-2pt}r{-2pt}){1-4}
\system{}                                & Literature-based & \CIRCLE~(to the synthesis)              & \CIRCLE~(explicit)      \\
\bottomrule
\end{tabular}
\end{table*}

\section{Related Works}

We review prior work on how perspectives evolve through collaboration and why that evolution requires sensemaking ({\S}\ref{sec:rel_1}), on how multi-agent ideation systems configure and evolve the perspectives they assign to agents ({\S}\ref{sec:rel_2}), and on the divergent and convergent activities that perspective evolution sustains  ({\S}\ref{sec:rel_3}).

\subsection{Perspective Evolution in Collaborative Hypothesis Generation}\label{sec:rel_1}

Research ideation is an iterative, non-linear process in which ideas emerge, develop, and take new directions as researchers encounter new information and interpretations~\cite{popper2005logic, schickore2014scientific}. As researchers develop hypotheses, they interpret relevant literature through their current understanding of the problem, while new findings can in turn change that understanding~\cite{hope2023computational, klein2007data}. Klein's data--frame account captures this reciprocal process: a frame guides which information researchers attend to and how they interpret it, while incoming data can prompt them to question and revise that frame~\cite{klein2007data}. Hypothesis generation therefore depends on both the evidence available and the perspective through which researchers interpret it. Collaboration introduces additional perspectives into this process. Colleagues may approach the same problem with different assumptions, explanations, and criteria, drawing attention to relationships or limitations that are less visible from a single framing~\cite{schickore2014scientific}. Working through these differences can change both the hypotheses researchers develop and the perspectives through which they understand the problem. As perspectives evolve, they influence what researchers consider next, creating new starting points for further ideation.

First, collaboration reveals differences in how researchers understand and develop an initial research direction. When a researcher brings a tentative direction to colleagues, they may reach different conclusions because they rely on different assumptions, explanations, and criteria~\cite{al2020supporting}. These differences can introduce alternative ways of understanding the problem and broaden the directions considered during hypothesis generation~\cite{hong2004groups}.

Second, researchers work through these differences through deliberation, examining where their perspectives conflict, where they align, and whether and how the developing hypothesis should change~\cite{saeed2021integrating}. Disagreements identify questions that remain unresolved, while areas of agreement establish a shared basis for further reasoning. In this way, deliberation clarifies differences among perspectives while bringing together insights that can refine the developing hypothesis.

Third, deliberation can change the perspectives themselves. Counterarguments can qualify earlier assumptions, new evidence can change how researchers interpret the problem, and alternative explanations can become part of their perspective~\cite{chen2007holistic}. These revised perspectives then shape how researchers interpret subsequent information and which directions they consider next~\cite{mirel2014scientists}. The researchers' perspectives, therefore, develop alongside the hypotheses they explore.

\subsection{Configuring and Evolving Perspectives in Multi-Agent Ideation Systems}\label{sec:rel_2}
Recent LLM-based multi-agent systems support ideation by assigning agents distinct personas that expose users to different perspectives on a problem~\cite{liu2025personaflow, liu2026perspectra, quan2026towards, chen2026critiquecrew, ma2026narrativeloom}. Across these systems, agent perspectives are configured through two broad approaches: role-based personas and domain-based personas. Role-based systems differentiate agents by assigning functional, occupational, or genre roles that shape how each contributes to the task. MultiColleagues represents occupation-based personas as colleagues that interact in explore and focus modes~\cite{quan2026towards}. CritiqueCrew assigns UX, product, and engineering roles to provide complementary design critiques, which a lead coordinator synthesizes and compares~\cite{chen2026critiquecrew}. NarrativeLoom uses ten genre-specific personas to generate alternative story beats in parallel for users to review and select~\cite{ma2026narrativeloom}. Domain-based systems differentiate agents by the research areas or expertise they represent. PersonaFlow constructs domain-expert personas from the research question, retrieved literature, or profiles of relevant authors, representing each through a role and associated expertise~\cite{liu2025personaflow}. Perspectra selects personas from a catalog organized around research areas, focus areas, and methodological skills~\cite{liu2026perspectra}.

Table~\ref{tab:related-systems} compares these systems across three aspects of perspective use: how perspectives are configured, whether their contributions remain visible during deliberation, and whether the perspectives themselves evolve as the discussion develops.

Configuration divides into two approaches. Role-based systems assign agents fixed functional or genre roles---colleagues in MultiColleagues~\cite{quan2026towards}, UX, product, and engineering reviewers in CritiqueCrew~\cite{chen2026critiquecrew}, genre storytellers in NarrativeLoom~\cite{ma2026narrativeloom}. Domain-based systems derive agents from research areas instead: PersonaFlow synthesizes domain-expert personas from the research question or from retrieved papers and their authors~\cite{liu2025personaflow}, and Perspectra draws agents from a catalog built by clustering a taxonomy of research areas and methodological skills~\cite{liu2026perspectra}.

In systems where agents deliberate with one another, attribution specifies the speaker of each message and thereby identifies the perspective to which that message belongs~\cite{quan2026towards,chen2026critiquecrew, liu2026perspectra}. MultiColleagues, for instance, gives each persona a distinct profile image and role-based message styling so that contributions remain identifiable across an extended discussion; participants reported that anchoring contributions to individual colleagues made it easier to follow up on an idea and to combine ideas into coherent outcomes~\cite{quan2026towards}.  Attribution alone, however, requires the researcher to reconstruct how a given perspective contributed to the developing discussion: what it supported or challenged, whether its contribution was taken up or revised, and which disagreements remained unresolved.

Support for perspective evolution is more limited. In MultiColleagues, CritiqueCrew, NarrativeLoom, and PersonaFlow, agents retain their initially configured personas throughout the interaction; changing a persona requires separate user intervention~\cite{quan2026towards, chen2026critiquecrew, ma2026narrativeloom, liu2025personaflow}. The discussion may introduce new ideas or disagreements, but the agent does not incorporate them into its perspective in later interactions. Perspectra provides partial support for this evolution through long-term memory, which periodically distills an agent's previous contributions, retrieved literature, and challenges from other agents into research-idea snippets that inform its subsequent reasoning~\cite{liu2026perspectra}. However, the system does not surface which parts of the deliberation motivated a particular change in the agent's perspective.

Taken together, prior systems provide mechanisms for introducing diverse agent perspectives, but offer less support for understanding how those perspectives develop through deliberation. Attribution can identify which agent produced a response, and Perspectra allows information from prior interaction to inform later reasoning, yet the relationship between what a perspective contributes and how it subsequently changes remains largely implicit. Researchers therefore have limited support for understanding how a perspective is configured, how it contributes during deliberation, and whether and how it changes through that deliberation~\cite{pareek2026sensemaking}.

\system{} addresses this gap by making the development of perspectives inspectable across formation, deliberation, and evolution. \fone{} forms literature-grounded perspectives so researchers can examine what informs each interpretation. \ftwo{} makes each perspective's contributions visible during deliberation and shows how those contributions affect the developing discussion. \fthree{} makes subsequent perspective changes inspectable by showing what changed, why it changed, and which discussion prompted it. Together, these components help researchers understand how perspectives form, how they contribute during deliberation, and how they develop through that deliberation.

\subsection{Divergent and Convergent Thinking Activities in Research Ideation}\label{sec:rel_3}
Scientific hypothesis generation is an iterative process of reasoning that explores a vast hypothesis space and refines hypothesis candidates~\cite{popper2005logic, schickore2014scientific}. \textbf{Divergent thinking} widens the region of the hypothesis space a researcher explores, pushing exploration past what they already know; Schunn and Klahr~\cite{schunn19954} observe that exhaustively searching available datasets surfaces insightful features precisely because it works through scientific facts thoroughly.
\textbf{Convergent thinking} then narrows that space, weighing candidates against multiple criteria, and Dunbar~\cite{dunbar1993concept} argues that verifying and focusing on particular data types or characteristics is indispensable to scientific discovery.
Iteration of both modes, repeating cycles of divergence and convergence, iteratively filters the expanded space until a small set of dependable candidates remains. As Sawyer~\cite{sawyer2013zig} emphasizes, a creative idea does not develop linearly within either mode, but through a non-linear process in which the two alternate again and again. Supporting both modes, along with the movement between them, is what enables researchers to arrive at hypotheses they can hold with confidence~\cite{klahr1988dual, schickore2014scientific, schunn19954, okada1997collaborative}.

Researchers' work in this alternation divides into two kinds, which we call \textit{advancing} and \textit{grounding}. Advancing changes the state of the working hypothesis: a candidate is introduced, two are merged, or one is kept and the rest set aside. Grounding leaves that state intact and brings existing material to bear on it---prior work, established criteria, or the researcher's own knowledge.
Both are essential for developing promising hypotheses, but they contribute differently: grounding shapes how candidates are judged, while advancing is what changes them. Introducing, merging, and committing to candidates each leave the working hypothesis in a different state, and the next round of deliberation builds on that updated state~\cite{sawyer2013zig}. Through this repeated updating, the region of the hypothesis space a researcher covers widens, and a promising hypothesis emerges within that region~\cite{hong2004groups, schunn19954}.

In this work, we explore designs that nudge participants to engage in divergent and convergent thinking through sensemaking over perspectives and deliberation. More specifically, we design perspective-guided deliberation in which users interact with diverse perspectives through activities such as synthesis, integration, reflection, and exploration, so that the interaction itself provides grounding and researchers can focus on advancing the working hypothesis.

\begin{table*}[t]
\centering
\caption{Participant demographics and involvement across four tasks: Formative study, Study I, Study II, and Evaluation. \textit{Prior role} marks formative-study participants who also took part in a later task, recorded at the later appearance: $P^{1}_{\mathrm{F}}$ and $P^{2}_{\mathrm{F}}$ continued into Study I, and $P^{3}_{\mathrm{F}}$, $P^{4}_{\mathrm{F}}$, and $P^{5}_{\mathrm{F}}$ into Evaluation. YoE: years of research experience.}
\renewcommand{\arraystretch}{1.2}
\setlength{\tabcolsep}{4pt}
\small
\begin{tabular}{@{}c l c l l c >{\raggedright\arraybackslash}p{3.6cm}@{}}
\toprule
\textbf{No.} & \textbf{Task} & \textbf{ID} & \textbf{Major / Discipline} & \textbf{Profession} & \textbf{YoE} & \textbf{Prior role} \\
\midrule
1 & \multirow{6}{*}{Formative study} & $P^{1}_{\mathrm{F}}$ & Bioengineering & Postdoc & 6 &  \\
2 &  & $P^{2}_{\mathrm{F}}$ & Electrical and Computer Engineering & PhD student & 4 &  \\
3 &  & $P^{3}_{\mathrm{F}}$ & Bioengineering & Postdoc & 7 &  \\
4 &  & $P^{4}_{\mathrm{F}}$ & Electrical and Computer Engineering & PhD student & 5 &  \\
5 &  & $P^{5}_{\mathrm{F}}$ & Mechanical Engineering & PhD student & 4 &  \\
6 &  & $P^{6}_{\mathrm{F}}$ & Chemical Engineering & Postdoc & 8 &  \\
\midrule
7 & \multirow{10}{*}{Study I} & $P^{1}_{\mathrm{I}}$ & Bioengineering & Postdoc & 6 & Formative study ($P^{1}_{\mathrm{F}}$) \\
8 &  & $P^{2}_{\mathrm{I}}$ & Electrical and Computer Engineering & PhD student & 4 & Formative study ($P^{2}_{\mathrm{F}}$) \\
9 &  & $P^{3}_{\mathrm{I}}$ & Computer Science & Undergraduate & 2 &  \\
10 &  & $P^{4}_{\mathrm{I}}$ & Health Sciences & PhD student & 3 &  \\
11 &  & $P^{5}_{\mathrm{I}}$ & Electrical and Computer Engineering & Master's student & 3 &  \\
12 &  & $P^{6}_{\mathrm{I}}$ & Health Sciences & Master's student & 2 &  \\
13 &  & $P^{7}_{\mathrm{I}}$ & Computer Science & Master's student & 2 &  \\
14 &  & $P^{8}_{\mathrm{I}}$ & Mechanical Engineering & PhD student & 5 &  \\
15 &  & $P^{9}_{\mathrm{I}}$ & Mechanical Engineering & PhD student & 5 &  \\
16 &  & $P^{10}_{\mathrm{I}}$ & Computer Science & PhD student & 4 &  \\
\midrule
17 & \multirow{8}{*}{Study II} & $P^{1}_{\mathrm{II}}$ & Bioengineering & PhD student & 5 &  \\
18 &  & $P^{2}_{\mathrm{II}}$ & Computer Science & Undergraduate & 2 &  \\
19 &  & $P^{3}_{\mathrm{II}}$ & Bioengineering & PhD student & 5 &  \\
20 &  & $P^{4}_{\mathrm{II}}$ & Bioengineering & Undergraduate & 2 &  \\
21 &  & $P^{5}_{\mathrm{II}}$ & Electrical and Computer Engineering & PhD student & 5 &  \\
22 &  & $P^{6}_{\mathrm{II}}$ & Health Sciences & Master's student & 3 &  \\
23 &  & $P^{7}_{\mathrm{II}}$ & Health Sciences & Master's student & 4 &  \\
24 &  & $P^{8}_{\mathrm{II}}$ & Electrical and Computer Engineering & PhD student & 7 &  \\
\midrule
25 & \multirow{4}{*}{Evaluation} & $P^{1}_{\mathrm{E}}$ & Bioengineering & Postdoc & 7 & Formative study ($P^{3}_{\mathrm{F}}$) \\
26 &  & $P^{2}_{\mathrm{E}}$ & Electrical and Computer Engineering & PhD student & 5 & Formative study ($P^{4}_{\mathrm{F}}$) \\
27 &  & $P^{3}_{\mathrm{E}}$ & Mechanical Engineering & PhD student & 4 & Formative study ($P^{5}_{\mathrm{F}}$) \\
28 &  & $P^{4}_{\mathrm{E}}$ & Health Sciences & PhD student & 5 &  \\
\bottomrule
\end{tabular}
\label{tab:participants}
\end{table*}

\section{Formative Study}\label{fs}
The formative study aimed to understand
(1) how researchers collaborate with colleagues to develop scientific hypotheses;
(2) how researchers turn to AI as an alternative when collaboration with colleagues is not feasible;
and (3) the limitations and opportunities of existing AI systems for supporting hypothesis development, which informed our design goals for a multi-agent system.

\subsection{Participants}
We recruited six participants: three postdoctoral researchers and three PhD candidates from bioengineering, electrical and computer engineering, mechanical engineering, and chemical engineering (Table~\ref{tab:participants}). Participants had 4--8 years of research experience ($M = 5.67$, $SD = 1.63$). We recruited participants through personal referrals and outreach to research labs. The Institutional Review Board (IRB) approved the study, and all participants provided informed consent.
Each participant received a \$30 gift certificate. 
When reporting interview quotes, we use $P^{X}_{\mathrm{F}}$ to denote participant number \textit{X}.

\subsection{Study Procedure}
The study consisted of three parts. First, we conducted a 30-minute in-depth interview covering (1) participants’ workflow in collaboration for hypothesis ideation, 
(2) their goals and strategies for using AI tools when collaborating with colleagues is not feasible, and
(3) the challenges and limitations they encounter when using AI tools for hypothesis development. 
Because participants had no prior experience with multi-agent systems, we focused on their use of existing AI tools.
Next, we observed participants for 20 minutes as they developed a hypothesis for a research problem from their ongoing work. Participants used their usual general-purpose LLM service (ChatGPT for all six) as they normally would, prompting it to adopt perspectives relevant to the research problem.
Finally, a 30-minute post-task interview examined participants' refinement strategies, challenges, and desired support. Each session lasted 1.5 hours.
We analyzed the interview transcripts using thematic analysis and iterative open coding~\cite{clarke2015thematic}. Two authors coded the transcripts for emerging themes, which the co-authors discussed until reaching consensus.




\subsection{Findings}\label{finding}

\subsubsection{Collaboration for Hypothesis Generation}\label{procedure} 
We found that collaborative hypothesis development involved three recurring stages:
(1) formulating an initial hypothesis from domain literature,
(2) engaging with collaborators who held different perspectives, and
(3) evolving perspectives and refining hypotheses around unresolved issues.
First, researchers formulated an initial hypothesis by interpreting domain literature through their own perspective. They reviewed prior work to identify findings, mechanisms, and unexplored areas, then organized them around questions aligned with their interests and perspectives. As  $P^{6}_{\mathrm{F}}$ described, \hl{\textit{``I start with papers that align with my interests and perspectives, particularly work by researchers whose perspectives are similar to my own. I also look through papers that I have already identified or listed, tracing what has been tried and what has not, until the hypothesis feels sharp enough.''}}
Next, researchers engaged with collaborators who held different perspectives. These collaborators introduced alternative viewpoints that revealed blind spots in the researchers' initial perspectives. This prompted researchers to reconsider and expand their perspectives. As $P^{3}_{\mathrm{F}}$ described, \hl{\textit{``During our meeting, other researchers challenged my perspective on the differentiation timeline, asking if the early-stage cell population was too heterogeneous. That feedback made me reconsider my assumptions about the timing of differentiation and scrutinize our flow cytometry data from scratch.''}} 
Finally, researchers used unresolved issues from earlier discussions to initiate further rounds, evolving their perspectives and refining their hypotheses through continued collaboration. For example, $P^{2}_{\mathrm{F}}$ described, \hl{\textit{``After a few months working with the control engineers, their pushback on the hardware side stopped feeling like a roadblock. I started reading it as a constraint I just hadn't accounted for yet. Once I could think in their terms too, the hypothesis got a lot sharper.''}}

This collaborative process typically unfolds over several weeks to months before experimental validation.
However, collaboration faced practical barriers from limited professional networks, scheduling constraints, and discomfort receiving critical feedback. For example, \hl{\textit{``At first, I found their questions difficult because they felt like challenges to myself. It was uncomfortable to share an idea that was still incomplete.''}} ($P^{5}_{\mathrm{F}}$).
As a result, researchers used AI as an accessible alternative for exploring and refining hypotheses.

\begin{table*}[t]
    \caption{Representational elements of a research perspective and their conceptual grounding.}
    \label{tab:perspective_representation}
    \small
    \setlength{\tabcolsep}{4pt}
    \renewcommand{\arraystretch}{1.2}
    \begin{tabularx}{\textwidth}{
        @{}
        >{\raggedright\arraybackslash}p{0.14\textwidth}
        >{\raggedright\arraybackslash}p{0.12\textwidth}
        >{\raggedright\arraybackslash}X
        >{\raggedright\arraybackslash}X
        @{}
    }
        \toprule
        \textbf{Role} &
        \textbf{Element} &
        \textbf{Definition} &
        \textbf{Conceptual Grounding} \\
        \midrule

        \multirow[t]{2}{=}{Core components}
        & Framing
        & The interpretive lens that shapes reasoning about the research problem.
        & Problem setting~\cite{schon1983reflective} and
        Data/Frame model of sensemaking~\cite{klein2006making}. \\

        \addlinespace

        & Position
        & The stance taken within the framing, expressing conclusions,
        qualifications, uncertainties, or proposed directions.
        & Claims and qualifiers in argumentation~\cite{toulmin2003uses} and
        epistemic stance in academic discourse~\cite{hyland2005stance,poole2019epistemic}. \\
        \midrule

        \multirow[t]{4}{=}{Supporting dimensions}
        & Scope
        & The aspects of the problem considered and
        conditions under which the perspective applies.
        & Contextual boundaries of theory~\cite{whetten1989what} and
        boundary conditions and generalizability~\cite{busse2017boundary}. \\

        \addlinespace

        & Explanation
        & An account of how or why the phenomenon occurs.
        & Explanatory rationale in theory development~\cite{whetten1989what} and
        mechanistic explanation~\cite{machamer2000thinking}. \\

        \addlinespace

        & Approach
        & Methods and strategies for investigating the problem.
        & Methodological resources of scientific perspectives~\cite{massimi2022perspectival} and
        methods in research design~\cite{maxwell2013qualitative}. \\

        \addlinespace

        & Significance
        & The rationale for investigating the problem and
        the potential scientific contribution of the investigation.
        & Research goals~\cite{maxwell2013qualitative} and
        opportunities for scientific contribution~\cite{locke1997constructing}. \\
        \bottomrule
    \end{tabularx}
    \Description{The table defines the core components (framing and position) and supporting dimensions (scope, explanation, approach, and significance) of a research perspective, alongside their conceptual grounding.}
\end{table*}

\subsubsection{Roles of AI in Research Ideation}\label{AIrole} 
Although prior multi-agent systems support diverse agent perspectives, none of our participants had prior experience with such systems. Instead, they relied on general-purpose AI services such as ChatGPT\footnote{\url{https://chatgpt.com/}} for individual hypothesis ideation.
To simulate collaboration, participants constructed alternative perspectives, deliberated with them, and updated them as discussions developed. First, participants constructed an alternative perspective by uploading papers with views different from or opposing their own and providing instructions to contextualize that perspective.

As $P^{4}_{\mathrm{F}}$ described, \hl{\textit{``When I was thinking about how to improve AI accuracy, I uploaded papers that focused more on efficiency, because that was a somewhat different perspective from my own. I wanted the LLM to help me compare these perspectives and find where they could be connected.''}}

Second, participants deliberated with these perspectives, either introducing them into an existing conversation or using separate conversations to keep their responses independent. Participants then summarized the discussions and compared their outputs to identify converging and conflicting points. As $P^{5}_{\mathrm{F}}$ described, \hl{\textit{``Sometimes I bring another perspective into the same conversation, but when I want to keep the opinions separate, I start a new chat. Then I look at the summary or at what each perspective said, and work out how to develop my hypothesis from there.''}} Participants also reconsidered how they framed the research problem in response to different perspectives. As $P^{1}_{\mathrm{F}}$ described, \hl{\textit{``I was initially thinking about toxicity as a problem with the compound itself, but the AI pointed out that the toxicity could depend on a specific metabolic pathway or cell type. That made me reconsider whether to focus on the compound or the underlying biological pathway.''}}

Finally, participants refined their hypotheses and updated the AI perspectives based on the discussion before continuing to further rounds. They incorporated convincing feedback into the hypothesis, while other feedback prompted them to search related literature or reframe the problem before updating the perspective and continuing. As $P^{6}_{\mathrm{F}}$ described, \hl{\textit{``When I searched for ways to improve the drug's solubility, the AI suggested polar groups with very different structures from my original compound, which made me reconsider the shape of the drug. When I was not fully convinced by something in the conversation, I looked for papers on similar structural modifications and used them to update the AI's perspective so we could have a more productive discussion.''}} 

\subsubsection{Key Challenges in the Current Workflow}\label{sec:challenge}
Our workflow observations revealed three challenges in configuring, deliberating with, and updating AI perspectives.
 
First, participants had no structured way to specify how an agent should interpret uploaded papers, leaving its stance, assumptions, and evidentiary standards opaque and sometimes misaligned with their intent. As $P^{3}_{\mathrm{F}}$ described, \hl{\textit{``I gave it three of Baker's papers and said `think like this,' but I couldn't tell what it actually took from them. It just sounded like a generic biologist.''}} 


Second, participants had difficulty understanding how each perspective shaped the discussion. Even when the discussion reached an agreement or exposed a disagreement, they could not tell what each perspective had contributed to that result. As $P^{1}_{\mathrm{F}}$ described, \hl{\textit{``Using several agents was useful, but it was hard to know what each of them had contributed to a given agreement.''}} This made it harder to judge how the discussion had arrived at its conclusions and which perspective to involve next. $P^{6}_{\mathrm{F}}$ added, \hl{\textit{``An agreement would come out, but I couldn't tell whether one side's position had been taken up or whether the two had met somewhere. So nothing came to mind about which perspective to add next.''}} 

Third, participants had difficulty determining how discussion outcomes should revise each perspective. They summarized the discussion, interpreted its implications themselves, and manually updated the corresponding perspective prompts. As $P^{2}_{\mathrm{F}}$ described, \hl{\textit{``The agents sometimes drifted away from the new discussion and its context, so I updated their perspectives myself. If I didn't, the context seemed to get tangled later on.''}} These revisions were not tracked as part of the discussion, leaving participants to remember what had changed and why across rounds.

\subsubsection{Elements of a Perspective}\label{sec:element}

Our findings showed that participants often defined AI perspectives indirectly through papers and instructions, making it difficult to distinguish one perspective from another. We therefore asked participants to examine their own research papers and identify the elements that distinguished different perspectives. Drawing on prior work on framing~\cite{entman1993framing}, we used two higher-level concepts as a starting point: \textit{Framing}, how a perspective understands the research problem, and \textit{Position}, where it stands within that framing. 
Table~\ref{tab:perspective_representation} shows six elements of a perspective that we identified from these interviews.

\subsection{Design Goals}
Based on these findings, we proposed three design goals for our system:
\begin{itemize}
\item \textbf{DG1. Representing a perspective as inspectable elements.} When configuring perspectives for multiple agents, the interface should make explicit what each perspective takes from the literature, so that users can tell one perspective from another.
\item \textbf{DG2. Surfacing each perspective's contribution to the deliberation.} When several perspectives deliberate, the interface should record what each perspective contributed across the deliberations, so that users can judge how far those outcomes can be trusted without rereading the exchanges.
\item \textbf{DG3. Carrying what the deliberation settled into the perspective evolution and the hypothesis.} When a deliberation concludes, the interface should make explicit how its outcome revises each perspective and the hypothesis, and leave what remains open as the starting point for the round that follows.
\end{itemize}

\begin{figure*}[t]
    \centering
    \includegraphics[width=0.95\linewidth]{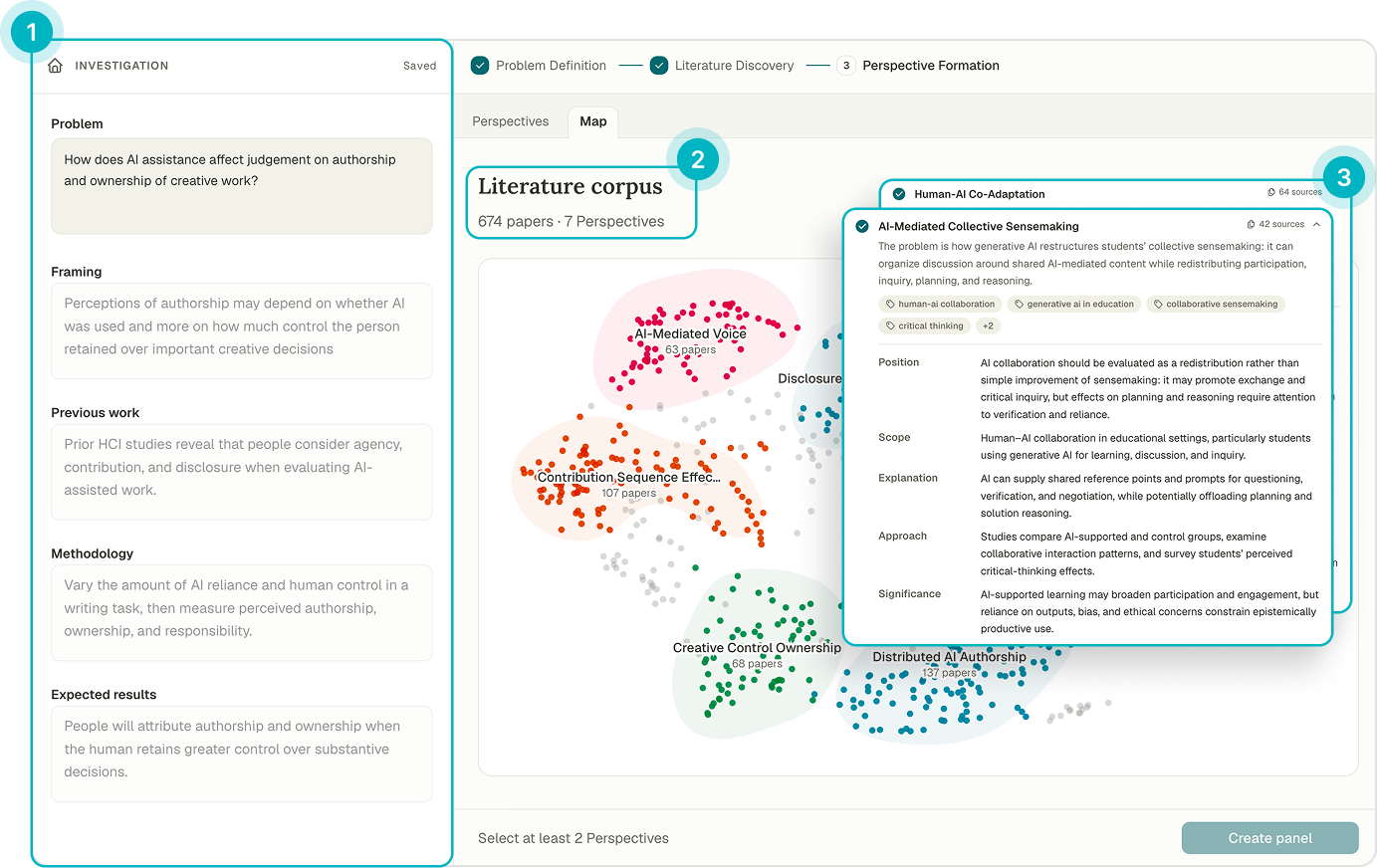}
    \caption{\fone interface.
    \ding{192} The Investigation Brief records the Problem, Framing, Previous Work, Methodology, and Expected Results and remains editable throughout the investigation.
    \ding{193} The Literature Map presents the retrieved corpus (674 papers) within labeled literature regions from which candidate Perspectives (seven) are formed.
    \ding{194} Perspective Cards present each Perspective's Framing, Position, Scope, Explanation, Approach, and Significance with supporting sources. Researchers select at least two perspectives and choose \emph{Create panel} to form the Perspective Ensemble.}
    \label{fig:formation}
\end{figure*}

\section{System Design \& Implementation}
\label{sec:system}

Guided by these design goals (DG1--3), we present \system{}, an interactive multi-agent system that supports research ideation through deliberation among diverse research perspectives.
We define a research perspective as a situated standpoint for investigating a problem, externalized as a structured representation that guides an agent's reasoning.

\system{} organizes this process into three components: \fone{}, \ftwo{}, and \fthree{}.
\fone{} establishes literature-grounded perspectives and identifies initial research questions to guide the investigation.
During \ftwo{}, agents examine these questions through exchanges among perspectives.
\fthree{} builds on the outcomes of deliberation to refine research ideas, revise perspectives, and identify new directions for inquiry.
Additional technical details appear in Appendix~\ref{techdetails}.

\subsection{\fone{}: Exploring and Forming Perspectives (DG1)}
\label{sec:stage1}

A researcher begins by outlining their research idea in an Investigation Brief (Figure~\ref{fig:formation}-\ding{192}), a working document organized into five sections: research problem, problem framing, previous work, proposed methodology, and expected results.
Based on the brief, \system{} organizes relevant literature into research communities and draws on these bodies of work to form distinct perspectives.
These perspectives may challenge the researcher's assumptions, broaden their understanding of the problem, or suggest approaches beyond their initial proposal.

\subsubsection{Literature Discovery and Mapping}
\label{sec:discovery}

To broaden literature coverage, \system{} derives complementary search directions from the Investigation Brief, targeting distinct conceptual and methodological aspects of the research problem.
Using Semantic Scholar's snippet search~\cite{kinney2023semantic}, the system retrieves relevance-ranked passages from indexed titles, abstracts, and body text, enabling paper discovery based on specific findings, methods, and arguments.

After relevance filtering, the system obtains metadata and SPECTER2 embeddings~\cite{singh2023scirepeval} for the retained papers.
Following prior work on science mapping~\cite{cobo2011science}, papers are clustered by semantic similarity.
This process combines UMAP~\cite{mcinnes2018umap} for dimensionality reduction with HDBSCAN~\cite{mcinnes2017hdbscan} for density-based clustering, as used in embedding-based topic modeling~\cite{grootendorst2022bertopic}.
The Literature Map (Figure~\ref{fig:formation}-\ding{193}) displays the resulting clusters as labeled regions, allowing researchers to inspect papers and compare research communities.

\subsubsection{Perspective Formation and Representation}
\label{sec:formation}

For each research community, the system synthesizes recurring concepts, explanations, and approaches from representative papers into a research perspective.
Each perspective comprises a framing and a position, contextualized by four supporting dimensions (Table~\ref{tab:perspective_representation}).
Researchers can trace each element to its supporting Literature Evidence and source passages.

\subsubsection{Investigation Planning}
\label{sec:investigation-planning}

Researchers compare perspectives alongside the Literature Map (Figure~\ref{fig:formation}-\ding{194}) and select at least two to form the Perspective Ensemble.
Agents propose research questions from their respective perspectives, with a tentative hypothesis and rationale for each.
Researchers then review these proposals and select questions for investigation or formulate their own.

\begin{figure*}[t]
    \centering
    \includegraphics[width=0.95\linewidth]{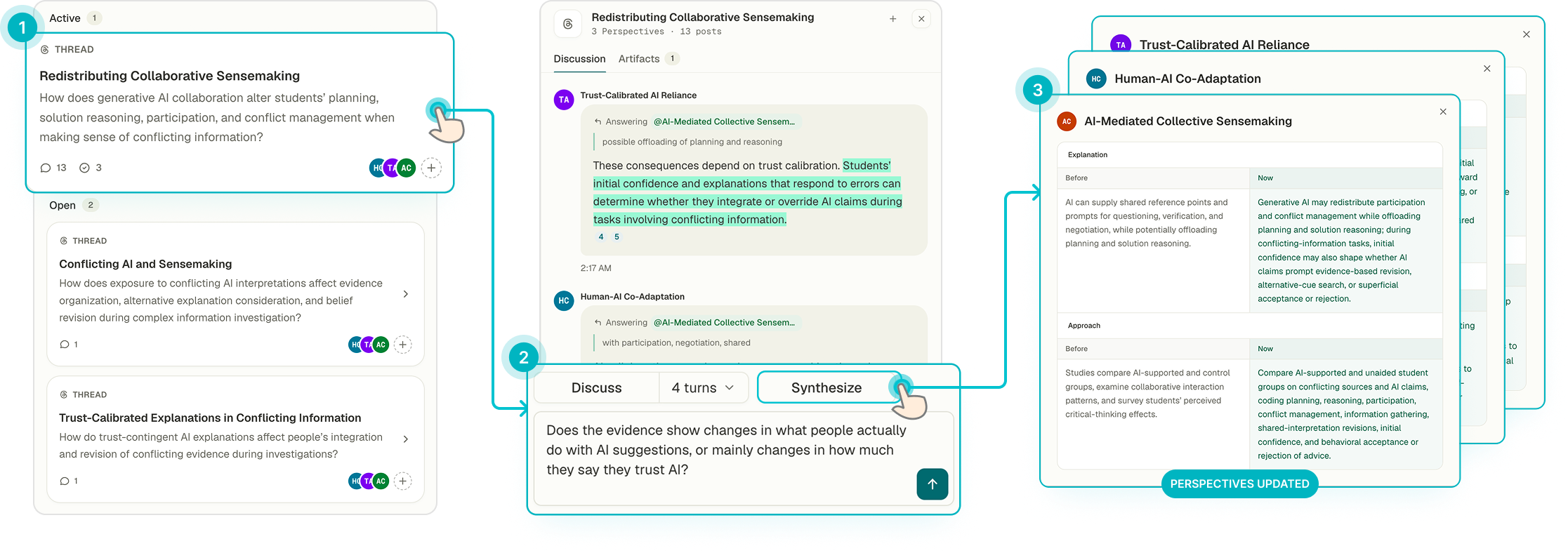}
    \caption{Perspective-guided deliberation and the transition to Perspective Evolution.
    \ding{192} Deliberative threads are organized as \emph{Active} or \emph{Open}, with each card showing its research question, discussion activity, and participating perspectives.
    \ding{193} Selecting a thread opens its discussion, where each contribution is labeled with the contributing perspective and linked to the earlier contribution or passage it addresses. Researchers request additional turns with \emph{Discuss} or select \emph{Synthesize} to generate a Working Synthesis.
    \ding{194} Perspective Reflection presents changes to perspective fields by juxtaposing their previous and revised content, shown here for \emph{Explanation} and \emph{Approach}, two dimensions that support the framing and position.}
    \label{fig:deliberation}
\end{figure*}

\subsection{\ftwo{}: Thread-based Deliberation (DG2)}
\label{sec:stage2}

\ftwo{} brings the perspectives selected during \fone{} into discussion, where agents challenge, qualify, and extend research ideas from different standpoints.
Researchers choose which questions to pursue in deliberative threads, steer exchanges among agents (\S\ref{sec:threads}), and decide when to generate a Working Synthesis of the discussion (\S\ref{sec:synthesis}).

\begin{figure*}[t]
    \centering
    \includegraphics[width=0.95\linewidth]{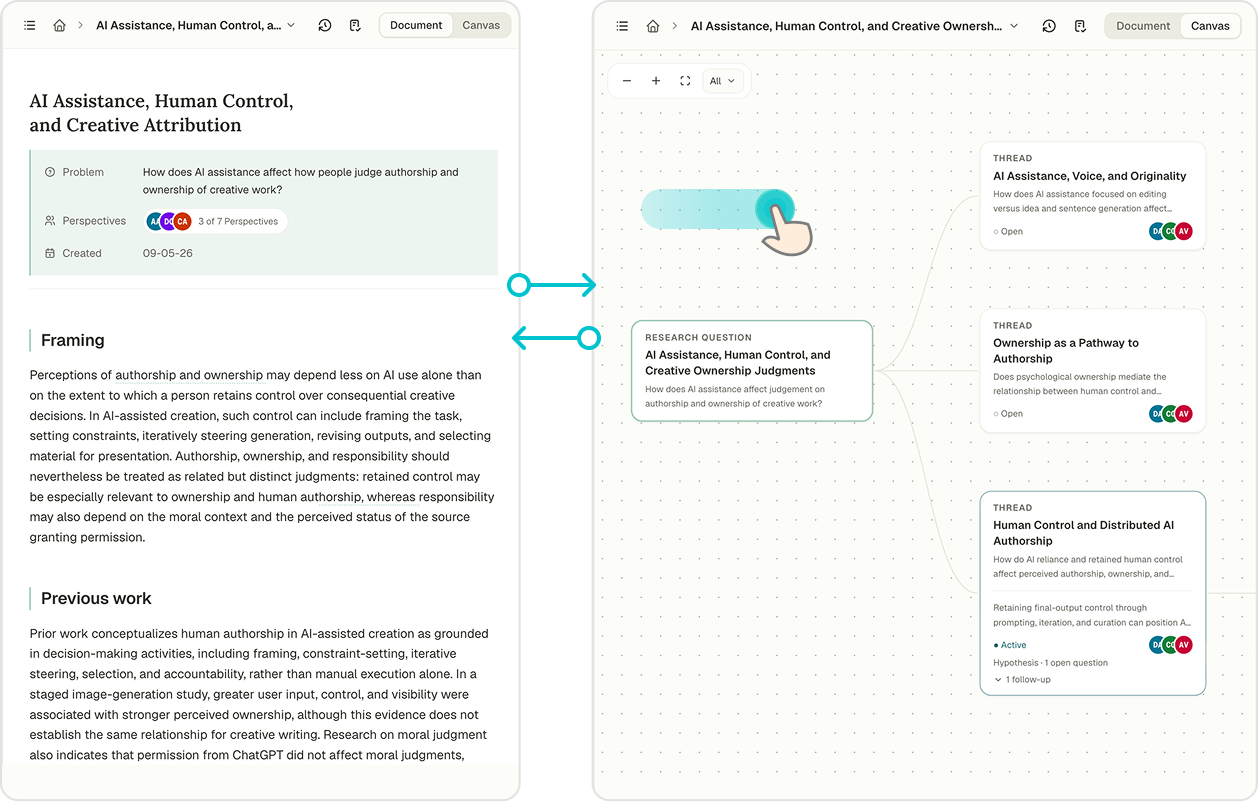}
    \caption{Document and Canvas views of an investigation.
    The Document view (left) presents the Investigation Brief with the research problem and participating perspectives.
    The Canvas view (right) organizes deliberative threads as branches extending from the research problem.
    Threads with a Working Synthesis can display resulting hypotheses, open questions, and follow-up directions, while suggested questions appear as prospective branches for researchers to consider.}
    \label{fig:canvas}
\end{figure*}

\subsubsection{Deliberative Threads}
\label{sec:threads}

Each \emph{deliberative thread} examines a specific question within the research problem stated in the Investigation Brief.
Confirming the proposals retained during Investigation Planning (\S\ref{sec:investigation-planning}) creates a separate thread for each selected question.
All agents in the ensemble participate by default, allowing each proposal to be examined from multiple perspectives.
Researchers can also formulate their own questions and select the participating agents.

Threads are organized as \emph{Active} or \emph{Open}, with each card showing its research question, discussion activity, and participating perspectives (Figure~\ref{fig:deliberation}-\ding{192}).
The Canvas view displays persistent threads as branches extending from the research problem, allowing researchers to navigate between threads and revisit earlier questions (Figure~\ref{fig:canvas}, right).

\emph{Agent contributions.} The system coordinates agent turns and suggests earlier contributions for agents to address (Appendix~\ref{techdetails}).
Each agent interprets the question through its current framing and responds to other contributions based on its position.
Agents may challenge an explanation, qualify a hypothesis by identifying relevant conditions, or suggest alternative approaches.
Empirical claims are supported by evidence from the literature underlying their perspectives and additional papers retrieved during deliberation.

\emph{Discussion view.} Contributions appear in chronological order, labeled by agent and linked to the earlier contribution or passage they address (Figure~\ref{fig:deliberation}-\ding{193}).
Numbered references accompanying empirical claims open cited passages alongside the agent's interpretation.
These links allow researchers to trace the development of ideas and distinguish source findings from agent inferences.

\emph{Steering controls.} Researchers can alternate between observing and actively steering exchanges among agents.
They control the pace of deliberation through \emph{Discuss} and \emph{Stop}, and direct the discussion by replying to contributions or @-mentioning agents.
Selecting a passage allows researchers to respond directly to its author (\emph{Quote reply}), request supporting evidence (\emph{Challenge}), or seek further explanation (\emph{Expand}).

\subsubsection{Working Synthesis}
\label{sec:synthesis}

At any point in a thread, the researcher can select \emph{Synthesize} to generate a Working Synthesis of the discussion (Figure~\ref{fig:deliberation}-\ding{193}).
The synthesis integrates ideas and supporting arguments developed across perspectives.
Areas of agreement, limitations, and open questions are documented with links to the relevant contributions and evidence.
Unresolved disagreements remain explicit to inform further inquiry.
When the discussion motivates a testable hypothesis, the synthesis outlines a tentative prediction and rationale.
Researchers can continue deliberation and request an updated synthesis to incorporate subsequent contributions.

During Evolution (\S\ref{sec:stage3}), the Working Synthesis informs perspective revisions, proposed changes to the Investigation Brief, and follow-up questions.

\begin{figure*}[t]
    \centering
    \includegraphics[width=0.95\linewidth]{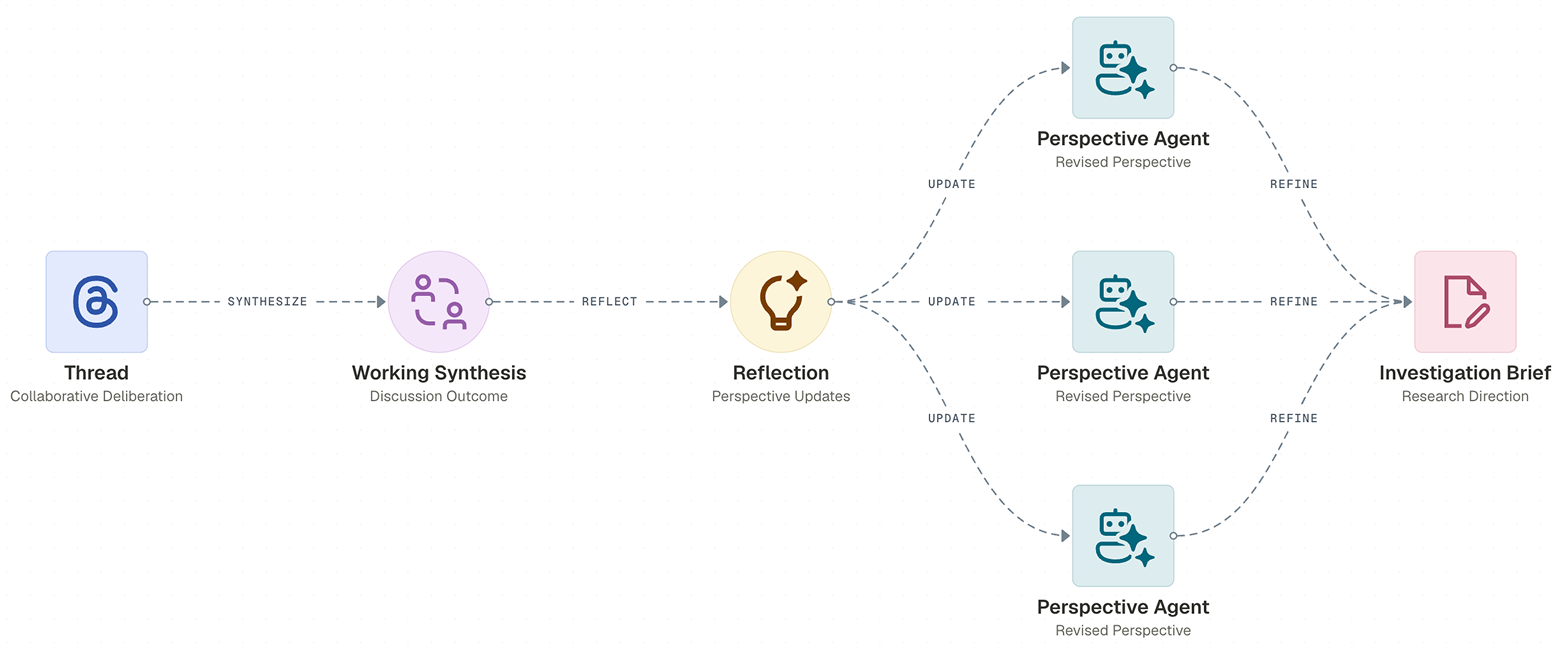}
    \caption{\fthree{} workflow.
    Following synthesis, agents reconsider their framing and position in light of the ideas and evidence from deliberation.
    The Working Synthesis also informs proposed revisions to the Investigation Brief and follow-up questions.
    }
    \label{fig:evolution}
\end{figure*}

\subsection{\fthree{}: Reflection, Refinement, and Follow-up Inquiry (DG3)}
\label{sec:stage3}

The outcomes of \ftwo{} form the basis for \fthree{}, where agents reflect on their perspectives and consider how to integrate insights from other perspectives.
Researchers build on these insights to refine their research ideas and explore new directions for investigation.

\subsubsection{Perspective Reflection}
\label{sec:reflection}

Following synthesis, each participating agent considers whether the ideas and evidence in the Working Synthesis change how it interprets the research problem (framing) or the judgment it draws within that interpretation (position).
The agent may retain its perspective or revise its framing, its position, or both.

Perspective revisions are applied automatically.
Through the revision history, researchers can compare an agent's framing or position before and after a revision and trace the agent's rationale to the contributions and literature that informed the change (Figure~\ref{fig:deliberation}-\ding{194}).

\subsubsection{Brief Refinement}
\label{sec:refinement}

The system also compares the Working Synthesis with the current Investigation Brief and proposes revisions that incorporate insights from deliberation.
For example, a qualification of a hypothesis may prompt a change to the expected results, while an alternative study design may inform the proposed methodology.
Each proposal highlights additions and deletions within the corresponding section and provides a rationale for the change (Figure~\ref{fig:evolution}).
Unlike perspective revisions, changes to the brief require researcher approval.
Researchers can accept, edit, or reject individual proposals before applying their decisions.

Researchers can also edit the brief directly or annotate passages with notes or requests for agent input.
In response to a request, the agent proposes a rewrite of the annotated passage for the researcher to review before applying the change.

\subsubsection{Follow-up Inquiry}
\label{sec:emergent}

The system uses the Working Synthesis and the current Investigation Brief to formulate follow-up questions that explore new directions or address unresolved issues from deliberation.
These questions appear as prospective branches in the Canvas view, allowing researchers to consider directions for further inquiry (Figure~\ref{fig:canvas}, right).
Selecting a suggestion opens a new deliberative thread linked to the discussion that prompted the question.
In subsequent threads, agents reason from their latest perspectives and use the current Investigation Brief as context.

\subsection{Implementation}
\label{sec:implementation}

\system{} is implemented as a web application with a Next.js\footnote{\url{https://nextjs.org/}}, React, and TypeScript frontend and a Python backend. React Flow\footnote{\url{https://reactflow.dev/}} and Dagre\footnote{\url{https://github.com/dagrejs/dagre}} implement the Canvas, D3\footnote{\url{https://d3js.org/}} renders the Literature Map, and Tiptap\footnote{\url{https://tiptap.dev/}} supports document editing and annotations. FastAPI\footnote{\url{https://fastapi.tiangolo.com/}} exposes backend endpoints, PostgreSQL\footnote{\url{https://www.postgresql.org/}} stores investigation and revision state, and LangGraph\footnote{\url{https://www.langchain.com/langgraph}} coordinates checkpointed human-in-the-loop workflows.

DSPy~\cite{khattab2024dspy} implements structured language-model operations. Perspective Agents share task-specific modules, which receive the current perspective, evidence, and discussion context as inputs. We use OpenAI's \texttt{gpt-6-luna} and \texttt{gpt-6.1-terra} models\footnote{\url{https://developers.openai.com/api/docs/models}}. \texttt{gpt-6-luna} supports search planning, evidence extraction, perspective naming, proposal generation, and interactive deliberation, while \texttt{gpt-6.1-terra} supports perspective synthesis, generation of the Working Synthesis, reflection, document revision, and follow-up generation. Literature retrieval follows the discovery pipeline described in \S\ref{sec:discovery}. Voyage rerankers\footnote{\url{https://docs.voyageai.com/docs/reranker}} select evidence during Formation and Deliberation. Evidence extraction identifies scientific claims and study details from retrieved passages and retains only items whose supporting quotations occur verbatim in their mapped source passages. Perspective validation requires Literature Evidence references for every nonempty field. Perspective reflection compares discussion inputs with each perspective and proposes refinements only to fields it identifies as affected. Additional model, retrieval, agent, and workflow details appear in Appendix~\ref{techdetails}.

\section{Study I: Comparison with Group-Chat Deliberation}
We evaluated \system{} in two within-subjects studies. Study~I evaluates the three main components of \system{} (\fone{}, \ftwo{}, and \fthree{}) working together in hypothesis generation (RQ1, RQ2). 
Study~II then narrows the focus to the central component, \fthree{} ({\S}\ref{sec:studyii}).

\begin{itemize}
\item RQ1 (Study~I): How does \system{} affect the quality of researchers' hypotheses and their experience of generating them, compared with group-chat deliberation?
\item RQ2 (Study~I): How do researchers configure, deliberate with, and evolve perspectives over a session, and how does their interaction with the agents differ from group-chat deliberation?
\item RQ3 (Study~II): What does supporting perspective evolution contribute to hypothesis quality, experience, and interaction, compared with the persona-based agents of prior systems?
\end{itemize}

\subsection{Baseline}\label{Baseline}
The baseline is a group-chat multi-agent system modeled on the chat-based LLM that we observed in the formative study ({\S\ref{finding}}). The baseline keeps the core \system{} workflow but omits the explicit perspective-sensemaking mechanisms at each stage (Figure~\ref{fig:baseline-interface} in the appendix). In perspective configuration, participants build paper-grounded perspectives from retrieved papers and edit each role, but the baseline does not support literature clustering and element extraction. In deliberation, participants discuss three suggested topics, message agents directly, and manage agents and turns, but the baseline does not show each perspective's contribution. In hypothesis revision, the baseline updates the hypothesis directly from each discussion summary, without displaying perspective evolution or generating follow-up questions.

\begin{table*}[t]
\caption{Codebook for participants' prompts. Eight subprocesses adapted from Boldt~\cite{boldt2019artistic} and Boldt and Kaufman~\cite{boldt2025creative}.} 
\label{tab:codebook}
\small
\begin{tabular}{@{}p{2.1cm}p{5.6cm}p{6.4cm}@{}}
\toprule
\textbf{Code} & \textbf{Definition} & \textbf{Example} \\
\midrule
\textsc{generation}  & Proposes a new idea that builds on the discussion so far & ``Does annealing-induced interlayer crystallization improve electronic transport by simultaneously reducing residual stress and eliminating interfacial structural defects in GaN-on-Si?'' \\
\textsc{exploration} & Pushes the discussion toward a new direction outside what has been discussed & ``SO, user satisfaction has no impact, which means researchers had to look into cognitive load? What does that mean for this question'' \\
\textsc{synthesis}   & Combines two or more existing candidates into one and carries it forward & ``The diffusion-kinetics account and the baseline-stability account both explain the 37\,\textdegree C signal advantage---is there something that satisfies both?'' \\
\textsc{selection}   & Commits to one candidate and sets the rest aside & ``Between user satisfaction and cognitive load, go with cognitive load and narrow the hypothesis to that.'' \\
\textsc{comparison}  & Brings in new references, methods, or cases to check the current discussion against & ``Okay, is that more effective than the clinic-based monitoring?'' \\
\textsc{knowledge}   & Draws on prior knowledge or experience as grounds for the current discussion & ``In most competitive ELISAs, the nonspecific binding is always the highest signal, which could concentrate, so it is somehow impossible to increase the binding.'' \\
\textsc{evaluation}  & Judges the validity, strength, or fit of a candidate already present & ``then any limitations for applying home monitoring for the patients?'' \\
\textsc{anchoring}   & Revisits the goals and constraints of the task, tightening the criteria the discussion rests on & ``keep in mind we are building to specifically simulate a scientist not just any human. A domain expert who can on behalf of human interact with a H-AI or HCI system'' \\
\bottomrule
\end{tabular}
\end{table*}

\subsection{Participants}\label{participant} 
We recruited 10 participants (Table~\ref{tab:participants}), including engineering and science researchers with 2 to 6 years of research experience ($M = 3.60$, $SD = 1.43$). Participants had diverse domain backgrounds and were recruited through university mailing lists and social media platforms. The study was conducted remotely over Zoom\footnote{https://www.zoom.com/} and participants were compensated with \$40. This study was approved by the university’s Institutional Review Board (IRB). 
When reporting interview quotes, we use $P^{X}_{\mathrm{I}}$ to denote participant number \textit{X}.

\subsection{Study Procedure}\label{tasks}
We used a counterbalanced within-subjects design in which each participant completed two hypothesis-generation tasks: one using \system{} and one using the baseline group-chat interface.
Participants submitted a scientific hypothesis on their research problem as the final output, consisting of four sections: framing, previous work, methodology, and expected results.
Before the study, participants completed a pre-session questionnaire covering demographics, research background, and frequency of LLM use. The questionnaire also collected two research problems, one for each condition, which participants had prepared to meet two criteria: (1) interest and familiarity, a topic participants cared about and knew well; and (2) comparable difficulty, with similar scope, complexity, effort, and required domain knowledge. To reduce a difficulty confound, expert evaluators ($P^{1}_{\mathrm{E}}$, $P^{2}_{\mathrm{E}}$, and $P^{3}_{\mathrm{E}}$) then checked that the two topics were comparable.

Each session lasted approximately 120 minutes: a five-minute introduction to the study goals and consent, two 50-minute tasks separated by a five-minute break, and a 10-minute semi-structured interview.
Each task had four phases. First, the researcher walked participants through the condition's interface for five minutes, demonstrating every feature on a sample research idea, and participants practiced with the system. Second, in a 10-minute solo phase, participants drafted the four sections of a hypothesis using papers from Google Scholar; this draft served as the point of comparison for the final output. Third, participants worked with the system for 30 minutes. Fourth, participants completed a five-minute post-task survey on cognitive load, usability, and support for divergent and convergent thinking, all on seven-point Likert scales.
The final interview covered the experience with both systems, changes in scientific reasoning, configuring and evolving perspectives, divergent and convergent thinking, and the features found most helpful for scientific ideation (Appendix~\ref{app:interview}).
Participants were asked to think aloud throughout both tasks, and all sessions were recorded for analysis.

\subsection{Measurement}~\label{sec:measurment}
To evaluate our research questions, we collected and analyzed qualitative and quantitative data, including improved hypothesis quality, surveys, think-aloud data, and interviews. 

\subsubsection{Quality of Submitted Hypotheses.}~\label{sec:LLM_Acs}
We performed an LLM-as-a-judge evaluation of participants' hypothesis quality on the five criteria of the self-assessment survey: novelty, plausibility, significance, testability, and evidence support. To avoid self-preference bias~\cite{panickssery2024llm}, we considered only judges different from the generation model in \system{} (\texttt{gpt-6-luna} and \texttt{gpt-6.1-terra}): Gemini 3.1 Pro\footnote{\url{https://deepmind.google/models/model-cards/gemini-3-1-pro/}}, Claude Opus 5\footnote{\url{https://www.anthropic.com/news/claude-opus-5}}, and Grok 4.5\footnote{\url{https://x.ai/news/grok-4-5}}.
We selected the judge by agreement with expert ratings.
Four researchers ($P^{1}_{\mathrm{E}}$--$P^{4}_{\mathrm{E}}$), whose combined expertise covers every participant's research domain, rated fifteen hypotheses on the same criteria. We ranked the hypotheses by mean score across the five dimensions, split the ranking into lower, middle, and upper groups, and randomly drew five hypotheses from each group, confirming that each group included hypotheses from all four domains. Claude Opus 5 agreed most closely with the experts, with an average Krippendorff's $\alpha$ of 0.76 across the five dimensions (Gemini 3.1 Pro: 0.73; Grok 4.5: 0.74).
We supplied both the initial hypothesis and the revised final hypothesis as context and prompted the judge to rate each on a 1--7 Likert scale for all five dimensions in a pairwise manner ({\S}\ref{sec:evalqual} in the appendix). To ensure consistency, we ran ten independent judgments and averaged the scores by dimension for each participant and condition. The degree of improvement for metric $m$ and pair $i$ is the difference between the averaged final and initial scores, $\Delta_{i,m} = \mu^{\text{final}}_{i,m} - \mu^{\text{init}}_{i,m}$.

\subsubsection{Analysis of System Logs and Prompts.}\label{sec:promt_analysis}
We collected every prompt participants sent to the agents in both conditions and analyzed them qualitatively for moments of divergent and convergent thinking (Table~\ref{tab:codebook}).
We first compiled the full set of creative subprocess codes from two prior works~\cite{boldt2019artistic, boldt2025creative}, yielding 13 codes ({\S}\ref{sec:codebook-development} in the appendix). Two researchers in bioengineering ($P^{1}_{\mathrm{E}}$) and electrical and computer engineering ($P^{2}_{\mathrm{E}}$) piloted this set on a subset of the prompts. We merged rarely used codes into related ones or dropped them, producing the final set of eight codes reported in Table~\ref{tab:codebook}.
The same two researchers then coded all prompts independently with the final codebook, reaching a Cohen's $\kappa$ of 0.83. Remaining discrepancies were resolved through discussion. 
Of the 162 prompts (83 baseline, 79 \system{}), we excluded 23 (14 baseline, 9 \system{}) that could not be assigned to any code (e.g., vague or off-task responses), leaving 139 prompts (69 baseline, 70 \system{}) coded into the eight categories.

\subsubsection{Survey.}~\label{sec:survey} Post-session surveys collected participants' subjective feedback on their experience: the NASA-TLX~\cite{hart1988development} for cognitive load, the System Usability Scale (SUS)~\cite{brooke1996sus} for usability, and questions on support for divergent and convergent thinking~\cite{jeon2025supporting}. The full set of survey items is provided in Table~\ref{tab:detail_results} in the appendix.

\section{Study I Results}\label{results}

We report findings by research question (RQ1 and RQ2) and analyze user interactions, survey responses, and think-aloud data.
Quality dimensions ($m = 5$), survey items (NASA-TLX: $m = 3$; SUS: $m = 10$; divergent and convergent support: $m = 3$), and prompt codes ($m = 8$) are compared with two-sided Wilcoxon signed-rank exact tests~\cite{wilcoxon1945individual} on within-participant pairs.
Survey instruments ($m = 3$) and the code distribution are tested as a whole with exact sign-permutation omnibus tests. Multiple comparisons are Bonferroni-corrected~\cite{bonferroni1936teoria} for $m$ tests.

\subsection{\system{} Supported Both the Outcome and the Experience of Hypothesis Generation (RQ1)}\label{result_RQ1}
This subsection reports how \system{} affected the novelty and plausibility of hypotheses ({\S}\ref{sec:rq1_r_1}), usability and cognitive load ({\S}\ref{sec:rq1_r_2}), and support for divergent and convergent thinking ({\S}\ref{sec:rq1_r_3}). 
Under \system{}, plausibility and novelty rose from the initial draft to the final hypothesis. Participants also rated \system{} higher on usability and support for divergent and convergent thinking, and lower on mental demand and effort.

\begin{figure*}
    \centering
    \includegraphics[width=0.9\linewidth]{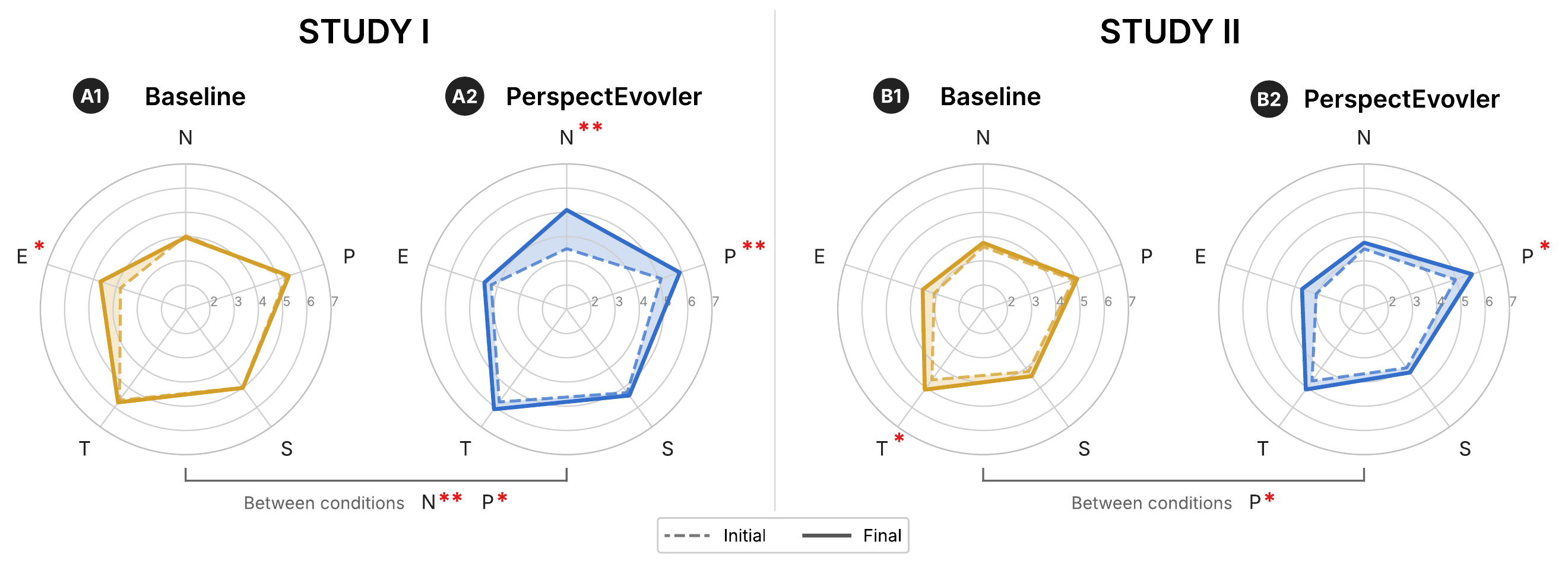}
    \caption{Radar graphs of hypothesis quality ratings (1--7) across five dimensions: novelty (N), plausibility (P), significance (S), testability (T), and evidence support (E). Left: Study~I ($n = 10$, group-chat baseline); Right: Study~II ($n = 8$, persona baseline). Mean initial and final ratings in baseline and \system{} conditions, with shading marking the gain from initial to final. Two-sided Wilcoxon signed-rank exact tests, Bonferroni-corrected within each panel ($^{*}p_{\mathrm{adj}}<.05$, $^{**}p_{\mathrm{adj}}<.01$). }
    \label{fig:qualityhypo}
\end{figure*}

\begin{figure*}
  \centering
  \includegraphics[width=0.85\linewidth]{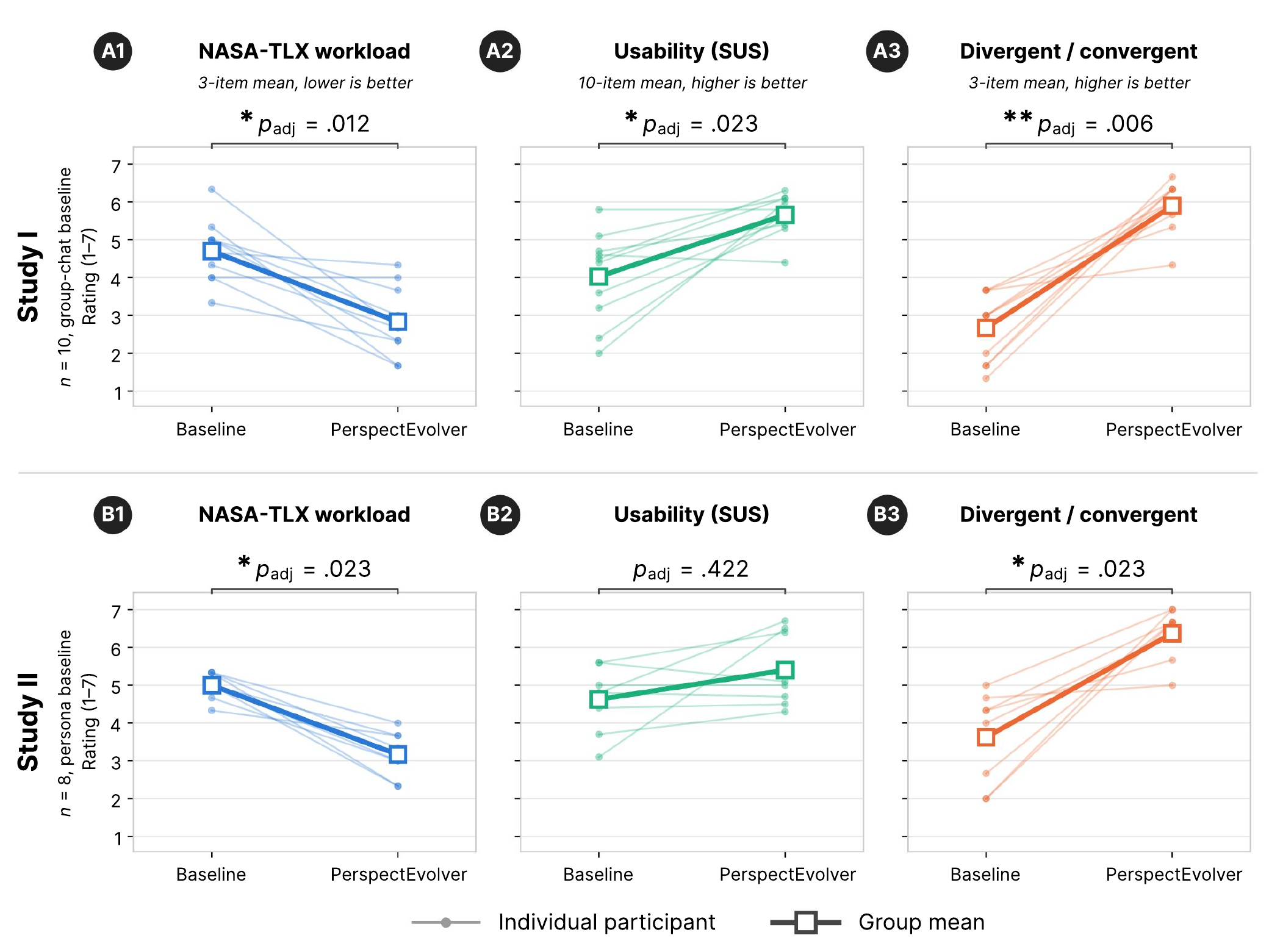}
  \caption{Workload, usability, and divergent/convergent support by condition.
    Row~A: Study~I ($n = 10$, group-chat baseline). Row~B: Study~II ($n = 8$,
    persona baseline). Light lines show individual participants, bold lines
    group means of the composite. Each panel reports an exact
    sign-permutation omnibus over the instrument's item-level differences,
    Bonferroni-corrected across the three instruments ($m = 3$);
    $^{*}p_{\mathrm{adj}} < .05$, $^{**}p_{\mathrm{adj}} < .01$. Item-level
    follow-ups: Table~\ref{tab:detail_results}.}
  \label{fig:survey}
\end{figure*}

\subsubsection{Improved Novelty and Plausibility of Written Hypotheses.}\label{sec:rq1_r_1}

We report the initial-to-final change within each condition and then compare that change between conditions, paired across participants. Under \system{}, novelty and plausibility rose from initial to final (Figure~\ref{fig:qualityhypo}-A2; $+$1.60 and $+$0.81; both $p_{\mathrm{adj}}$ = .010$^{**}$). Under the baseline, evidence support rose (Figure~\ref{fig:qualityhypo}-A1; $+$0.87, $p_{\mathrm{adj}}$ = .029$^{*}$), and no other dimension changed reliably. Between conditions, the gain was larger under \system{} for novelty (difference $+$1.67, $p_{\mathrm{adj}}$ = .010$^{**}$), with all ten participants moving in the same direction, and for plausibility (difference $+$0.70, $p_{\mathrm{adj}}$ = .020$^{*}$), with nine of ten. Significance, testability, and evidence support did not differ between conditions.

Taken together, \system{} was associated with greater improvements in hypothesis novelty and plausibility; significance and testability leaned the same way without reaching significance, and evidence support rose more under the baseline.

\subsubsection{Higher Usability and Lower Cognitive Load}\label{sec:rq1_r_2}
\system{} was rated higher on usability than the baseline
(Figure~\ref{fig:survey}-A2; SUS: $p_{\mathrm{adj}}$ = .023$^{*}$) and imposed lower workload (Figure~\ref{fig:survey}-A1; NASA-TLX: $p_{\mathrm{adj}}$ = .012$^{*}$); per-item results appear in
Table~\ref{tab:detail_results} in the appendix. Participants described the session as straightforward and quick to pick up, and said that the discussion and updated perspectives from each deliberation helped them grasp a complex multi-agent exchange at a glance. As $P^{7}_{\mathrm{I}}$ explained, \hl{\textit{``There is a lot to think about when you are talking with several agents, but it was organized intuitively, and having the whole thing in view on the canvas helped a great deal.''}}
This result suggests that supporting perspective formation and evolution lowers workload by absorbing coordination cost that would otherwise fall on the user.

\subsubsection{\system Facilitates Advancing Divergent and Convergent Thinking Activities}\label{sec:rq1_r_3}
\system{} was rated as supporting both divergence and convergence (Figure~\ref{fig:survey}-A3; $p_{\mathrm{adj}}$ = .006$^{**}$); per-item results appear in Table~\ref{tab:detail_results} in the appendix. Participants explored new regions of the hypothesis space through \system{} and developed what they found into a hypothesis; across that process, exploration and convergence felt like one continuous movement rather than two separate efforts. 
As $P^{5}_{\mathrm{I}}$ explained, \hl{\textit{``It was easy to explore different ideas and then narrow them down. I found the support especially helpful during the convergence stage.''}}
$P^{9}_{\mathrm{I}}$ further noted, \hl{\textit{``Seeing how perspectives developed gave each round more context. I could focus more on ideation without having to constantly check the context.''}}
This result suggests that supporting perspective formation and evolution facilitates divergent and convergent thinking by widening the hypothesis space with perspectives and then carrying those framings toward a direction.

\begin{figure*}
    \centering
    \includegraphics[width=0.9\linewidth]{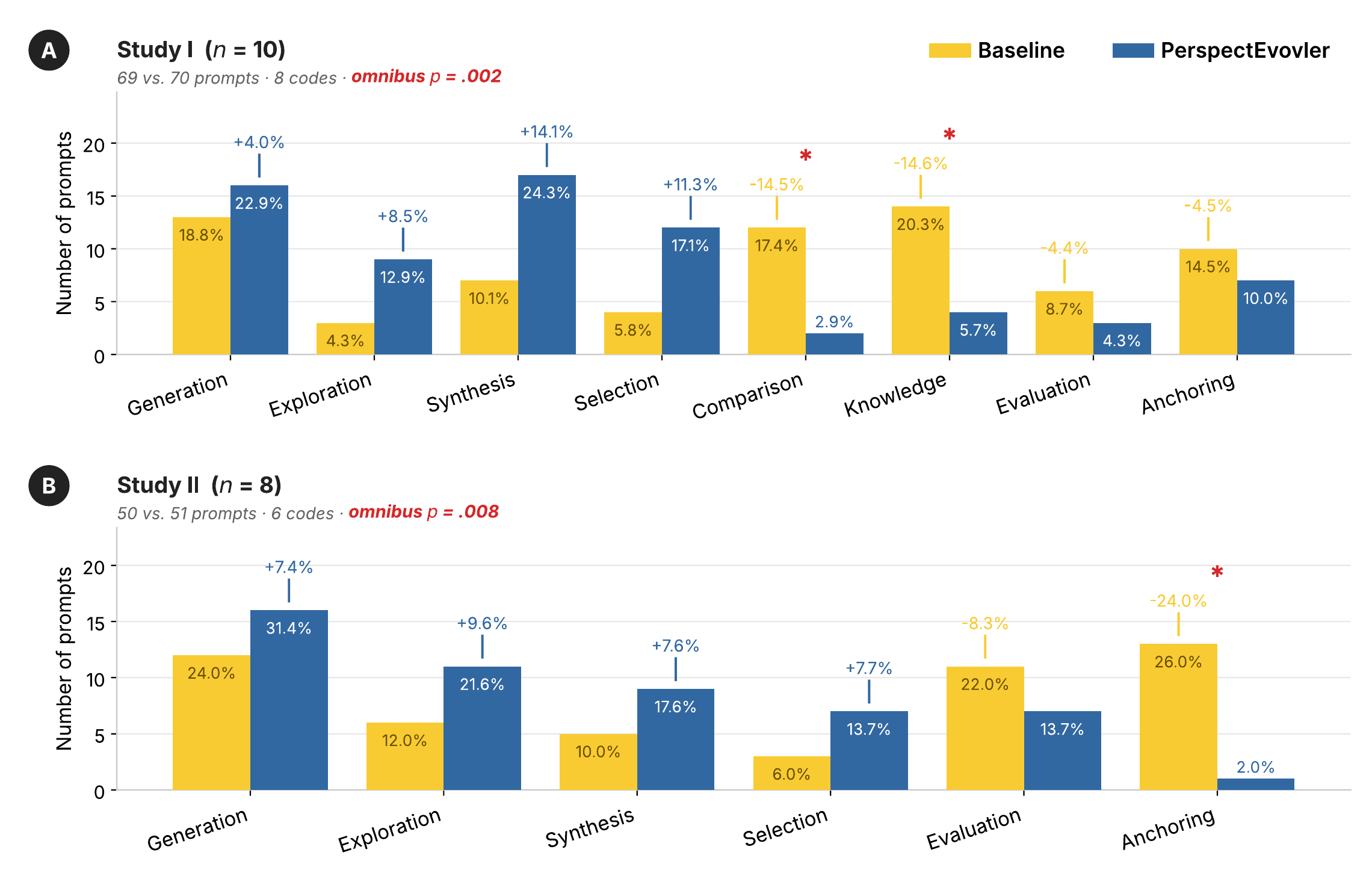}
    \caption{Number of participants' prompts coded into each ideation subprocess under the baseline and \system{}. Row~A: Study~I ($n = 10$, group-chat baseline; 8 codes). Row~B: Study~II ($n = 8$, persona baseline; 6 codes). Per-code comparisons are two-sided Wilcoxon signed-rank exact tests on each participant's share of prompts, Bonferroni-corrected by the number of codes observed in each study ($m = 8$ in Study~I, $m = 6$ in Study~II); $^{*}p_{\mathrm{adj}} < .05$. The omnibus $p$ tests each study's full code profile by exact sign permutation.}
    \label{fig:RQ3}
\end{figure*}

\subsection{\system Achieves Design Goals: Configuring, Deliberating, and Evolving (RQ2)}\label{RQ2}

In this section, we analyze system logs and think-aloud data to identify the designed affordances researchers drew on and how they read the system and its agents.

\subsubsection{Fewer Perspectives, Continually Evolved (DG1, DG3)}
Under \system{}, participants used a mean of 3.30 perspectives ($SD =$ 1.06) from 8.40 generated candidates drawn from a mean of 1,370 retrieved papers ($SD =$ 298). Building a perspective from a cluster made the perspective's stance easier to anticipate. As $P^{4}_{\mathrm{I}}$ explained, \hl{\textit{``Seeing the whole thing on the cluster map and going by the representative paper for each cluster, the perspectives were easier to understand than in the baseline.''}} $P^{5}_{\mathrm{I}}$ further noted, \hl{\textit{``Each paper came in six elements, so I could tell right away what the paper was saying.''}} In contrast, the baseline produced more perspectives ($M$ = 3.70, $SD =$ 1.16). In the baseline, participants configured perspectives directly from individual retrieved papers. This made a perspective quick to construct when a suitable paper was available, but the resulting perspective could be narrower or less representative.

\system{} started from fewer perspectives than the baseline, but those perspectives went through a mean of 2.95 updates ($SD =$ 2.03). Each time a thread closes, the perspectives are updated against the working synthesis and the researcher can review the update. Over a session, then, a researcher obtained positions suited to how the discussion had developed without configuring perspectives again. As $P^{8}_{\mathrm{I}}$ put it, \hl{\textit{``Every time the perspectives evolved, things moved along with where the discussion was, so it felt like collaborating with a colleague. Like they already knew without me saying it.''}}

Overall, participants used both construction and evolution: starting from fewer perspectives, a researcher could carry a discussion through positions that fit the developing context, at a lower cost than rebuilding the panel.

\begin{figure*}
    \centering
    \includegraphics[width=0.8\linewidth]{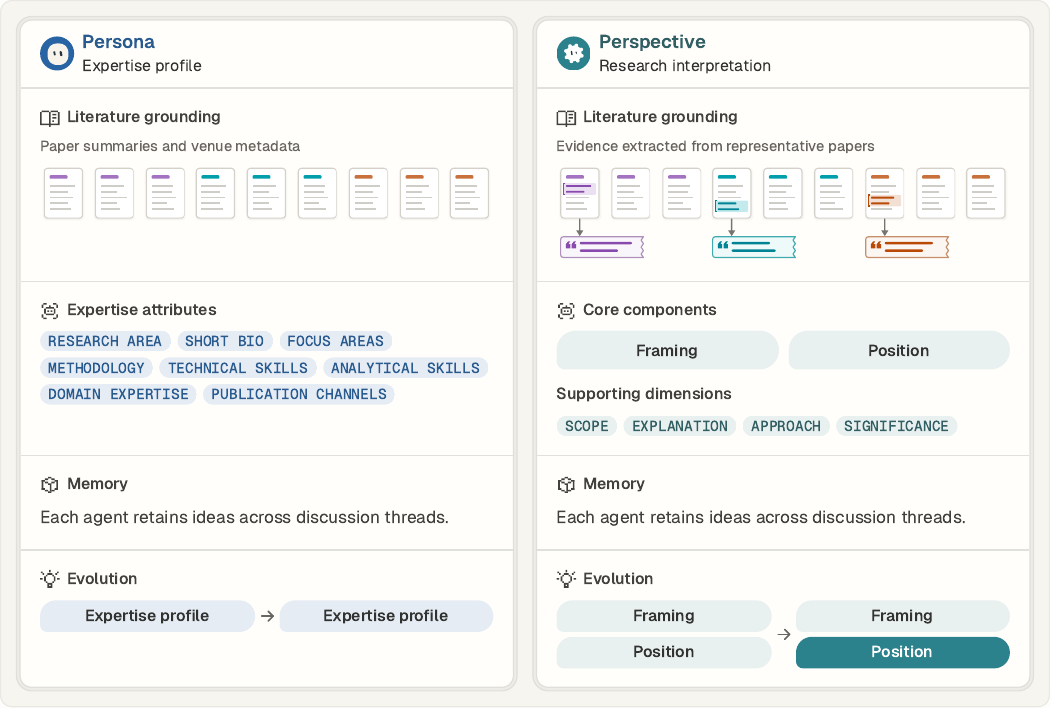}
    \caption{Comparison of agent representations and their evolution in the Persona and Perspective conditions.
    The highlighted position illustrates one possible revision following synthesis.}
    \Description{Two columns compare Persona and Perspective across literature grounding, representation, memory, and evolution. The Persona expertise profile draws on paper summaries and venue metadata. Its attributes include research area, short bio, focus areas, methodology, technical skills, analytical skills, domain expertise, and publication channels. The Perspective research interpretation draws on evidence from representative papers and comprises framing, position, scope, explanation, approach, and significance. Both conditions maintain persistent idea memory per agent. In the evolution row, arrows connect each representation before and after synthesis. The Persona expertise profile remains unchanged, whereas a revised position in the Perspective condition is highlighted in dark teal.}
    \label{fig:study-ii-baseline-profiles}
\end{figure*}

\subsubsection{Separate Threads, Visible Contributions, Recorded Revisions (DG2)}
Participants opened 42 threads in total; 27 were activated and 26 resolved, with a mean of 3.08 researcher turns per thread ($SD =$ 1.61, range = 1--7 turns). Threads ran mostly in sequence: a thread was opened before the previous one closed on 5 occasions, and 4 of 10 participants ran threads in parallel at least once. When a participant wanted one perspective's opinion, they named that perspective directly in the prompt.
Interaction inside a thread took three broad shapes. 
Among the 26 resolved threads, 1) in 14 threads a participant drove the thread by asking perspectives directly: $P^{6}_{\mathrm{I}}$ put six consecutive questions to one perspective, and $P^{4}_{\mathrm{I}}$ named three perspectives together across seven questions ($P^{4}_{\mathrm{I}}$, $P^{6}_{\mathrm{I}}$-$P^{10}_{\mathrm{I}}$); 2) In 7 threads a participant let the panel run on its own for several turns and then began questioning on the basis of that exchange: $P^{7}_{\mathrm{I}}$ took two continuations before stepping in ($P^{5}_{\mathrm{I}}$-$P^{7}_{\mathrm{I}}$); 3) In the last 5 threads a participant lifted a specific passage from the working synthesis and asked the authoring perspective to expand it: $P^{1}_{\mathrm{I}}$ sent a claim about closed-loop revision failing under misleading verification feedback back to its authoring perspective for elaboration ($P^{1}_{\mathrm{I}}$-$P^{3}_{\mathrm{I}}$). Ten of the 26 threads addressed a single perspective, and 16 addressed more than one.

After close interaction with the perspectives, each thread closed with a working synthesis, making visible what each perspective contributed and driving revision of the hypothesis. The system proposed 91 revisions; participants accepted 64 (70.3\%) as is, edited 25 (27.5\%) before accepting, and rejected 2 (2.2\%). Eighty-nine revisions reached the document ($M$ = 8.90, $SD =$ 4.15, range = 4--17). Methodology and Expected Results received 26 revisions each, Previous Work 21, and Framing 16, so the way a problem was approached and what it was expected to show changed more often than the problem statement itself. $P^{7}_{\mathrm{I}}$ mentioned  \hl{\textit{``It was very helpful that perspective-guided deliberation made visible what each agent had done and how it had contributed, and I could understand the context for multiple discussions.''}}

Deliberation and revision therefore worked as one loop rather than as separate stages. A participant directed the discussion by addressing specific perspectives, the discussion closed on a working synthesis showing which perspective contributed what, and the decision to carry that into the document followed from the same view. Moving a discussion into the document required no separate step, so a participant could run the loop several times within one session.

\subsection{Prompt Analysis: Advancing under \system{}, Grounding under the Baseline (RQ2)}~\label{sec:prompt_R1}

To understand how participants interacted with the agents, we analyzed the prompts used in \system{} and the baseline. As shown in Figure~\ref{fig:RQ3}-A, the distribution of subprocesses differed between the two conditions (exact sign-permutation omnibus, $p$ = .002). \system{} significantly decreased \textsc{comparison} (17.4\% vs.\ 2.9\%, $p_{\mathrm{adj}}$ = .016$^{*}$) and \textsc{knowledge} (20.3\% vs.\ 5.7\%, $p_{\mathrm{adj}}$ = .031$^{*}$). \textsc{Exploration} (4.3\% vs.\ 12.9\%, $p_{\mathrm{adj}}$ = .188), \textsc{synthesis} (10.1\% vs.\ 24.3\%, $p_{\mathrm{adj}}$ = .125), \textsc{selection} (5.8\% vs.\ 17.1\%, $p_{\mathrm{adj}}$ = .125), and \textsc{generation} (18.8\% vs.\ 22.9\%, $p_{\mathrm{adj}}$ = 1.000) rose without reaching significance, and neither \textsc{evaluation} (8.7\% vs.\ 4.3\%, $p_{\mathrm{adj}}$ = 1.000) nor \textsc{anchoring} (14.5\% vs.\ 10.0\%, $p_{\mathrm{adj}}$ = .500) differed between conditions.

Under \system{}, participants more often issued prompts that moved the discussion forward. For example, $P^{6}_{\mathrm{I}}$ issued a \textsc{synthesis} prompt, \hl{\textit{``What is the overall conclusion when you put all of your findings together?''}}, carrying the accounts into one statement rather than dropping any of them. After examining the alternatives and where they met, $P^{6}_{\mathrm{I}}$ moved to \textsc{selection}: \hl{\textit{``Of the three angles you raised---telemonitoring intensity, high-risk subgroups, and comparison against standard follow-up---I want to focus on the last. Tell me what that comparison involves.''}} 
These moves were available to participants because they did not have to assemble the grounds for advancing by hand. Updating the perspectives and the hypothesis against the current context reduced workload (Figure~\ref{fig:survey}-A1; $p_{\mathrm{adj}}$ = .012$^{*}$), which in turn supported planning for the subsequent step. $P^{9}_{\mathrm{I}}$ reported that \hl{\textit{``after exploring several hypotheses, reading what the working synthesis had settled made the choice of direction straightforward.''}}

By contrast, baseline participants more often issued prompts that grounded the existing direction in prior material. $P^{9}_{\mathrm{I}}$ first set the current direction against work already in hand (\textsc{comparison}): \hl{\textit{``Drift-diffusion work treats the boundary as set before the trial starts. Set my `revised during the task' claim against that framing.''}} Next came what the agents had not raised, supplied from personal experience (\textsc{knowledge}): \hl{\textit{``In the pilot runs I did, participants only slowed down after they had already made one visible error. Take that into account when you assess the expected results.''}}

The baseline provided discussion summaries, but did not maintain a structured working synthesis linked to perspective contributions or use discussion outcomes to evolve perspectives.
Because support for a synthesis that carried contributions across agents and rounds was lacking, participants had to re-establish that context themselves before the discussion by bringing in grounding of their own.
\textsc{comparison} and \textsc{knowledge} together accounted for 37.7\% of baseline prompts against 8.6\% under \system{}. 
The two conditions differed mainly in how the grounding needed to move the deliberation forward was represented and carried across the interaction. 
Taken together, these results suggest that \system{} carried that context across agents and rounds on participants' behalf, leaving more room to advance the hypothesis.

\section{Study II: Comparison with Persona-Based Agents}
\label{sec:studyii}

To examine what perspective evolution with the six elements contributes (RQ3), we compared \system{} with a persona baseline in which agents keep fixed expertise profiles. Study~II followed the same experimental design and procedure as Study~I.

\subsection{Baseline}

Prior work on multi-agent research ideation has used LLM-simulated expert personas to provide researchers with diverse scientific expertise~\cite{liu2025personaflow,liu2026perspectra}.
We therefore compared a persona-based version of \system{} (Persona, Figure~\ref{fig:study-ii-baseline-profiles}) with the full system (Perspective).
Both conditions shared literature discovery and mapping, canvas-based investigation, threaded deliberation, and synthesis-based refinement of the investigation brief.

The conditions differed in how agents were represented and how these representations could evolve through deliberation.
In the Persona condition, the system constructed expertise profiles, such as research area, bio, and methodology, from representative papers of paper clusters.
In the Perspective condition, the system synthesized the six elements of perspectives from the representative papers (\S\ref{sec:formation}).
In both conditions, each agent maintained a persistent idea memory, allowing ideas from earlier threads to inform subsequent deliberation.
Whereas Persona agents retained their initial expertise profiles, Perspective agents could revise their perspectives following synthesis (\S\ref{sec:reflection}).
Revised perspectives informed subsequent agent contributions and the selection of new ideas to retain.

This baseline also aligns with state-of-the-art interfaces, including Perspectra~\cite{liu2026perspectra} and PersonaFlow~\cite{liu2025personaflow}, in two respects: persona-based development of problems, studies, and methods on a canvas~\cite{liu2025personaflow}, and forum-based discussion in which users freely explore and develop focused topics with multiple agents~\cite{liu2026perspectra}.

\subsection{Procedure and Measurement}

\textit{Participants and procedure.} Eight participants completed both conditions (Table~\ref{tab:participants}), including two undergraduates, two master's students, and four PhD students.
They reported 2--7 years of research experience ($M = 4.13$, $SD = 1.73$).
We use $P^{X}_{\mathrm{II}}$ to denote participant $X$ in Study~II.
Recruitment and compensation followed Study~I ({\S}\ref{participant}).
Participants completed the same counterbalanced two-task procedure ({\S}\ref{tasks}), with a survey after each task and a final interview.

\textit{Measurement.} As in Study~I ({\S}\ref{sec:measurment}), we collected participants' initial and final hypotheses, survey responses, think-aloud data, and interviews.
The surveys assessed usability (SUS), workload (NASA-TLX), and perceived support for divergent and convergent thinking.
The LLM judge ({\S}\ref{sec:LLM_Acs}) rated each hypothesis on novelty, plausibility, significance, testability, and evidence support.

Two researchers in bioengineering ($P^{1}_{\mathrm{E}}$) and electrical and computer engineering ($P^{2}_{\mathrm{E}}$) coded participants' prompts with the codebook of Study~I ({\S}\ref{sec:promt_analysis}). Of the 122 prompts (59 baseline, 63 \system{}), we excluded 21 (9 baseline, 12 \system{}) that could not be assigned to any code (e.g., vague or off-task responses), leaving 101 prompts (50 baseline, 51 \system{}). No prompt was coded as \textsc{comparison} or \textsc{knowledge}, so the analysis used the remaining six subprocesses.

\begin{figure*}
    \centering
    \includegraphics[width=1\linewidth]{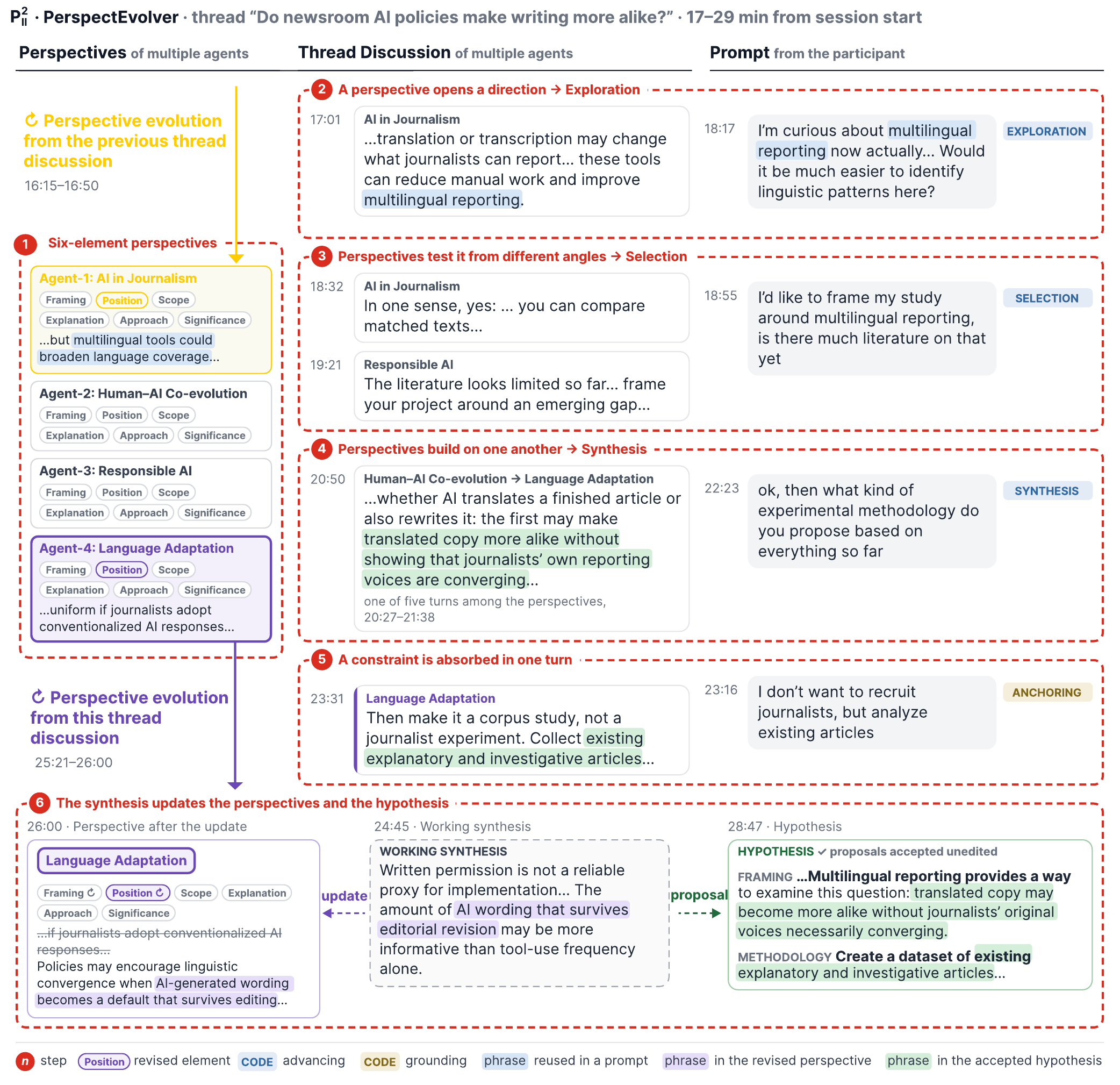}
    \caption{An illustration of how $P^{2}_{\mathrm{II}}$ developed a hypothesis across one thread discussion as the perspectives evolved; a position revised in the previous thread opened multilingual reporting as a direction, which the participant and the agents carried forward through \textsc{Exploration}, \textsc{Selection}, \textsc{Synthesis}, and \textsc{Anchoring}. }
    \label{fig:case_steps}
\end{figure*}

\subsection{Study II Results}\label{results_II}
We report findings organized by RQ3, analyzing 
hypothesis quality ({\S}\ref{sec:hq_r2}), experience ({\S}\ref{sec:exp_r2}), and interaction ({\S}\ref{sec:prompt_r2}). 
The statistical analysis method is the same as in Study I ({\S}\ref{results}).

\subsubsection{Improved Plausibility of Written 
Hypotheses}\label{sec:hq_r2}

As in Study~I, we report the initial-to-final change within each condition and then compare that change between conditions. Under \system{}, plausibility rose from initial to final (Figure~\ref{fig:qualityhypo}-B2; $+$0.73, $p_{\mathrm{adj}}$ = .039$^{*}$); under the baseline, testability rose (Figure~\ref{fig:qualityhypo}-B1; $+$0.50, $p_{\mathrm{adj}}$ = .039$^{*}$). No other dimension changed reliably in either condition. Between conditions, the gain was larger under \system{} for plausibility (difference $+$0.57, $p_{\mathrm{adj}}$ = .039$^{*}$), with all eight participants moving in the same direction. Novelty (\system{} $+$0.26 vs.\ baseline $+$0.17), significance ($+$0.24 vs.\ $+$0.24), testability ($+$0.44 vs.\ $+$0.50), and evidence support ($+$0.62 vs.\ $+$0.50) did not differ between conditions (all $p_{\mathrm{adj}}$ = 1.000).
Taken together with Study~I, plausibility was the only dimension that improved more under \system{} against both baselines. The two conditions differed only in the agents' representation: six-element perspectives that evolved with the discussion versus fixed expertise profiles. Evolving perspectives showed participants where the discussion stood after each thread. Participants could then develop the hypothesis from points that earlier threads had already grounded in the literature, and plausibility measures exactly this fit with established knowledge. Building on that ground, participants could push toward more promising hypotheses. 
$P^{5}_{\mathrm{II}}$ explained, \hl{\textit{``I discussed with the agents over three rounds, and because the agreement from each previous round had been updated, I could easily focus on the next round's discussion.''}} $P^{7}_{\mathrm{II}}$ noted, \hl{\textit{``I used the six elements as a barometer for understanding several rounds at once. With more rounds, they would be even more useful.''}}

To ensure a fair comparison between the two conditions, we compared token use, model calls, latency, and estimated cost for every session (Table~\ref{tab:cost} in the appendix). The two conditions did not differ in tokens, calls, or cost, so the effects reported above are unlikely to follow from additional computation under \system{}.

\subsubsection{Comparable Usability, Lower Cognitive Load, and Stronger Divergent--Convergent Support}\label{sec:exp_r2}

\textit{Usability.} The two conditions did not separate on usability (Figure~\ref{fig:survey}-B2; $p_{\mathrm{adj}}$ = .422). No individual item showed a reliable difference; perceived inconsistency favored \system{} before correction ($p$ = .031) but not after ($p_{\mathrm{adj}}$ = .312), and at $n = 8$ no SUS item can reach the corrected threshold in any case. The difference from Study~I appears to follow from a baseline that keeps the same interface, except for the agents' representation and its evolution.

\textit{Cognitive load.} \system{} imposed lower workload than the baseline (Figure~\ref{fig:survey}-B1; $p_{\mathrm{adj}}$ = .023$^{*}$), reducing cognitive load on two of the three demand items (mental demand: $p_{\mathrm{adj}}$ = .023$^{*}$; effort: $p_{\mathrm{adj}}$ = .047$^{*}$; frustration: $p_{\mathrm{adj}}$ = .656).

\textit{Divergent and convergent support.} \system{} was rated as supporting both divergence and convergence (Figure~\ref{fig:survey}-B3; $p_{\mathrm{adj}}$ = .023$^{*}$). Among the three items, \system{} was rated higher on extending the boundary of hypothesis generation through the exploration of multiple perspectives ($p_{\mathrm{adj}}$ = .047$^{*}$) and on narrowing toward a promising direction through the evaluation of perspectives ($p_{\mathrm{adj}}$ = .023$^{*}$), with the item on iterating between the two in the same direction without reaching significance ($p_{\mathrm{adj}}$ = .117).

\subsubsection{Advancing under \system{}, Grounding under the Baseline}~\label{sec:prompt_r2}
As shown in Figure~\ref{fig:RQ3}-B, the distribution of subprocesses differed between the two conditions (exact sign-permutation omnibus, $p$ = .008). \system{} significantly decreased \textsc{anchoring} (26.0\% vs.\ 2.0\%, $p_{\mathrm{adj}}$ = .047$^{*}$). The shares of \textsc{generation} (24.0\% vs.\ 31.4\%, $p_{\mathrm{adj}}$ = 1.000), \textsc{exploration} (12.0\% vs.\ 21.6\%, $p_{\mathrm{adj}}$ = .188), \textsc{synthesis} (10.0\% vs.\ 17.6\%, $p_{\mathrm{adj}}$ = .469), and \textsc{selection} (6.0\% vs.\ 13.7\%, $p_{\mathrm{adj}}$ = .188) rose without reaching significance, and \textsc{evaluation} (22.0\% vs.\ 13.7\%, $p_{\mathrm{adj}}$ = .938) did not differ between conditions. As in Study~I~({\S}\ref{sec:prompt_R1}), the advancing subprocesses were more frequent under \system{} without reaching significance, whereas the subprocess significantly higher under the baseline differed (\textsc{anchoring} rather than \textsc{comparison} and \textsc{knowledge}).

In Study~II, six-element perspectives helped participants develop hypotheses while making sense of the multi-agent discussion, as in $P^{2}_{\mathrm{II}}$'s session (Figure~\ref{fig:case_steps}). The thread opened from a position that \textit{AI in Journalism} had revised in the previous thread~(1). $P^{2}_{\mathrm{II}}$ took the phrase \textit{multilingual reporting} from that turn and asked whether linguistic patterns would be easier to identify there~(2, \textsc{Exploration}), then framed the study around it~(3, \textsc{Selection}). As the perspectives built on one another, Human--AI Co-evolution distinguished translating a finished article from rewriting it, the first making \textit{translated copy more alike without journalists' own voices converging}, and $P^{2}_{\mathrm{II}}$ asked for a methodology based on the discussion so far~(4, \textsc{Synthesis}). A constraint to analyze existing articles rather than recruit journalists~(5, \textsc{Anchoring}) was absorbed in a single turn, and the Working Synthesis then revised all four positions. The hypothesis $P^{2}_{\mathrm{II}}$ accepted unedited carried the distinction from the fourth step and the corpus from the fifth~(6). $P^{2}_{\mathrm{II}}$ reflected in the interview: \hl{\textit{``Checking the perspectives really helped me understand why each agent was saying what it was saying\ldots{} when you're working with a bunch of agents, it helped me keep track of the context. It definitely made it easier to develop my ideas.''}}

Conversely, baseline participants more often issued \textit{grounding} prompts. Some asked the agents to judge whether claims already in the discussion held up (\textsc{Evaluation}): $P^{8}_{\mathrm{II}}$ questioned the figures the agents cited three times, \hl{\textit{``Why did you mention the number 250~m? Is it reasonable?''}} and \hl{\textit{``So, why did you mention 1.3~km? What is the reason for this number?''}}, and $P^{5}_{\mathrm{II}}$ rejected a proposed procedure as circular, \hl{\textit{``the way you proposed is more like a chicken-and-egg problem.''}} Others restated the research goal or constraints to keep the discussion on track (\textsc{Anchoring}): two of $P^{1}_{\mathrm{II}}$'s three prompts pulled the agents back to the stated goal, \hl{\textit{``Not define a target, but find ways to nominate targets''}} and \hl{\textit{``Don't need to waste time talking about existing targets / well-known targets like PD1, BTG1''}}, and $P^{2}_{\mathrm{II}}$ narrowed the scope, \hl{\textit{``I'm not as focused on interactive journalism, moreso traditional text.''}}

The two conditions therefore differed in how readily participants could make sense of the agents. Under \system{}, the perspectives showed why each agent argued as it did, and that reading carried into the thread discussion. Perspective evolution carried the reading into the following threads, so each new discussion opened from an established context. Under the baseline, participants worked out the agents' positions from what the discussion had already said, checking a claim or restating a goal, and no such reading carried across threads. These results suggest that sensemaking of agent perspectives supports continuity across a series of multi-agent discussions, so that participants spend their turns advancing the hypothesis rather than rebuilding context.

\section{Discussion}
In this section, we reflect on what designing and evaluating \system{} revealed, and draw two design implications for multi-agent systems that support hypothesis generation. We then discuss the limitations of the present work and directions for future research.

\subsection{Beyond Configuration: Evolving Perspectives in Human--AI Sensemaking}
Sensemaking in human--AI research ideation involves both \textit{constructing} multiple perspectives on a problem and \textit{evolving} those perspectives as new evidence and interpretations reshape the research direction. As the research direction develops, researchers must assess how each perspective interprets the problem and whether it remains relevant to the research being pursued.

Prior multi-agent ideation systems primarily support configuring perspectives, while subsequent changes are manual or implicit~\cite{liu2025personaflow, liu2026perspectra, quan2026towards}. \system{} makes perspective evolution inspectable by externalizing how each perspective contributes to the developing research direction and how its interpretation shifts over time. Unresolved disagreements and questions can redirect research by identifying aspects of the problem that require further examination. \system{} preserves these issues as follow-up questions, allowing outcomes from earlier deliberation to shape what researchers investigate next. In both studies, hypotheses developed with \system{} gained more plausibility, consistent with externalized perspective evolution linking each round to the rounds before it~\cite{kirsh2010thinking, hollan2000distributed}. With that link in place, interaction with multiple agents stayed coherent across rounds, and the discussion could advance from what earlier rounds had settled while cognitive load fell. Plausibility matters because only a hypothesis that fits established knowledge is worth the cost of an experiment.

Beyond scientific research, this approach may apply to domains in which work develops through deliberation among multiple perspectives. Such settings require that (1) perspectives can be represented through interpretable elements, (2) deliberation outcomes can be traced to the perspectives that shaped them, and (3) those outcomes can revise the perspectives used as the work develops.
For example, in legal counsel, (1) perspectives can be represented through issue, governing doctrine, scope, and anticipated counterargument~\cite{guha2022legalbench}; (2) deliberation can establish a provisional position on the governing doctrine while preserving which perspectives and authorities shaped that position and leaving issues such as damage calculation unresolved; and (3) subsequent argument or evidence can revise those perspectives as unresolved issues are examined further.

\subsection{Design Implication 1: Externalize Grounding, Preserve Researcher Judgment}

Supporting perspective evolution frames the researcher's main role in multi-agent collaboration as continually reconciling an emerging direction with earlier interpretations~\cite{klein2007data}. Researchers must reconstruct what earlier discussions settled, trace ideas to the perspectives that introduced them, and judge how each outcome should affect the hypothesis and the perspectives ({\S}\ref{sec:challenge}). \system{}'s persistent threads, contribution provenance, and revision histories keep earlier discussions in view, so researchers need not recover the record from conversation history~\cite{hutchins1995cognition,hollan2000distributed}. The model generates the record and can be wrong, so human verification remains necessary. With a verified record, researchers can move beyond understanding past rounds and extend the hypothesis with confidence, deciding which candidate to retain, merge, or set aside. No body of prior work determines what is worth pursuing in a researcher's own inquiry. Systems that support divergence and convergence should therefore carry this grounding and leave advancing the hypothesis to the researcher~\cite{horvitz1999principles}.

This also risks overreliance on AI~\cite{kim2025fostering}. As the system takes on more of the record, researchers may accept the record without checking. Participants rejected only two of 91 proposed revisions in Study~I (2.2\%) and one of 53 in Study~II (1.9\%), which may indicate overreliance. PaperTrail~\cite{martinboyle2026papertrail} breaks LLM answers into claims, matches the claims to evidence in the source papers, and flags unsupported claims to prevent overreliance. Researchers became more cautious about LLM answers, but the extent of editing did not change significantly, which the authors attribute to the cognitive cost of verification. In line with PaperTrail, \system{} opens cited passages on demand and requires researchers to accept, edit, or reject each proposed revision, so researchers can weigh the evidence before deciding. A follow-up study could go one step further and test whether asking researchers to confirm the evidence before accepting a revision~\cite{buccinca2021trust} helps catch more overstated claims.

\subsection{Design Implication 2: Extending Ensembles by Evolution Rather Than Addition}
Widening the hypothesis space an ensemble of perspectives covers encourages new ideas. If perspectives can only be revised manually as an idea develops, the only way to extend the ensemble to fit the context is to add agents, and cognitive load rises accordingly~\cite{pareek2026sensemaking}. Our work instead kept the number of perspectives small, supported sensemaking of how perspectives evolve, and produced hypotheses rated more plausible than those in the baseline.

An evolved perspective accumulates changes across rounds while remaining a single inspectable unit. Because that unit is made explicit, each element showing what the perspective now holds, the researcher works with the unit rather than with the individual changes inside it, a form of chunking that suggests load need not scale with what each perspective has accumulated~\cite{cowan2001magical}. This points to a further dimension along which an ensemble can be extended: not only the number of perspectives present, but the capacity of those perspectives to develop through deliberation.

Room for improvement remains in how far sensemaking of perspective evolution reduces load. As deliberation proceeds and evolved perspectives converge, contrast weakens, and admitting a new perspective into the ensemble can raise the load again. As $P^{6}_{\mathrm{I}}$ mentioned, \hl{\textit{``When I bring a new agent into the discussion, it is still hard to decide what belongs in the ensemble. A recommendation that reflects the context of my deliberation would free more energy for creative decisions.''}} Supporting sensemaking of perspective evolution may therefore defer the point at which load arises rather than remove the load itself: while perspective evolution sustains diversity, the ensemble needs no recomposition, and the cost of selection returns only once evolution alone no longer produces contrast. For cognitive load, this points to recommending new perspectives from the context of the deliberation and the researcher's intent, rather than leaving that selection to the researcher alone.

\subsection{Limitations and Future Work}

First, the time spent with each system (30 minutes) and the size of the participant pool ($n$ = 10 in Study~I, $n$ = 8 in Study~II) may limit the generalizability of our findings. Participants discovered several high-quality hypotheses within the session, but in research practice a promising hypothesis takes shape over weeks and several meetings. The 18 participants may also not fully represent the space of research ideation domains. For future work, we plan to collaborate with more researchers and to conduct a long-term study of at least one week to enhance the generalizability of \system{}.

Second, using an LLM as a judge to evaluate submitted hypotheses may introduce bias. Even though the judge's ratings agreed with expert ratings (Krippendorff's $\alpha$ = 0.76), that agreement might not guarantee the ratings reflect what researchers in the field consider promising. Future work should complement automated evaluation with larger-scale expert assessment.

\section{Conclusion}

Multi-agent systems for ideation have focused on assigning diverse perspectives to agents, yet have largely left how those perspectives evolve through deliberation to the user. We presented \system{}, an interactive MAS that supports the sensemaking required to configure and evolve a perspective ensemble: each perspective is built from a cluster of literature and represented as six inspectable elements, deliberation runs in topic threads that condense into a statement of what settled and what remains open, and that statement revises the hypothesis and the perspectives while what no thread settled opens the round that follows. 
In two within-subjects studies with 18 science and engineering researchers, \system{} produced greater improvements in hypothesis plausibility and was rated higher in support for divergent and convergent thinking, while participants reported lower cognitive load.
Under \system{}, fewer participant prompts supplied grounding, suggesting that the system took over the effort otherwise spent recovering and organizing what a discussion had produced. We hope this work encourages the design of multi-agent systems in which perspectives evolve explicitly as deliberation unfolds.

\clearpage
\bibliographystyle{ACM-Reference-Format}
\bibliography{Reference}

\clearpage
\appendix
\section{Appendix}

\begin{figure*}[t]
    \centering

    \begin{minipage}[t]{0.34\textwidth}
        \centering
        \includegraphics[
            width=\linewidth,
            trim=520 50 520 50,
            clip
        ]{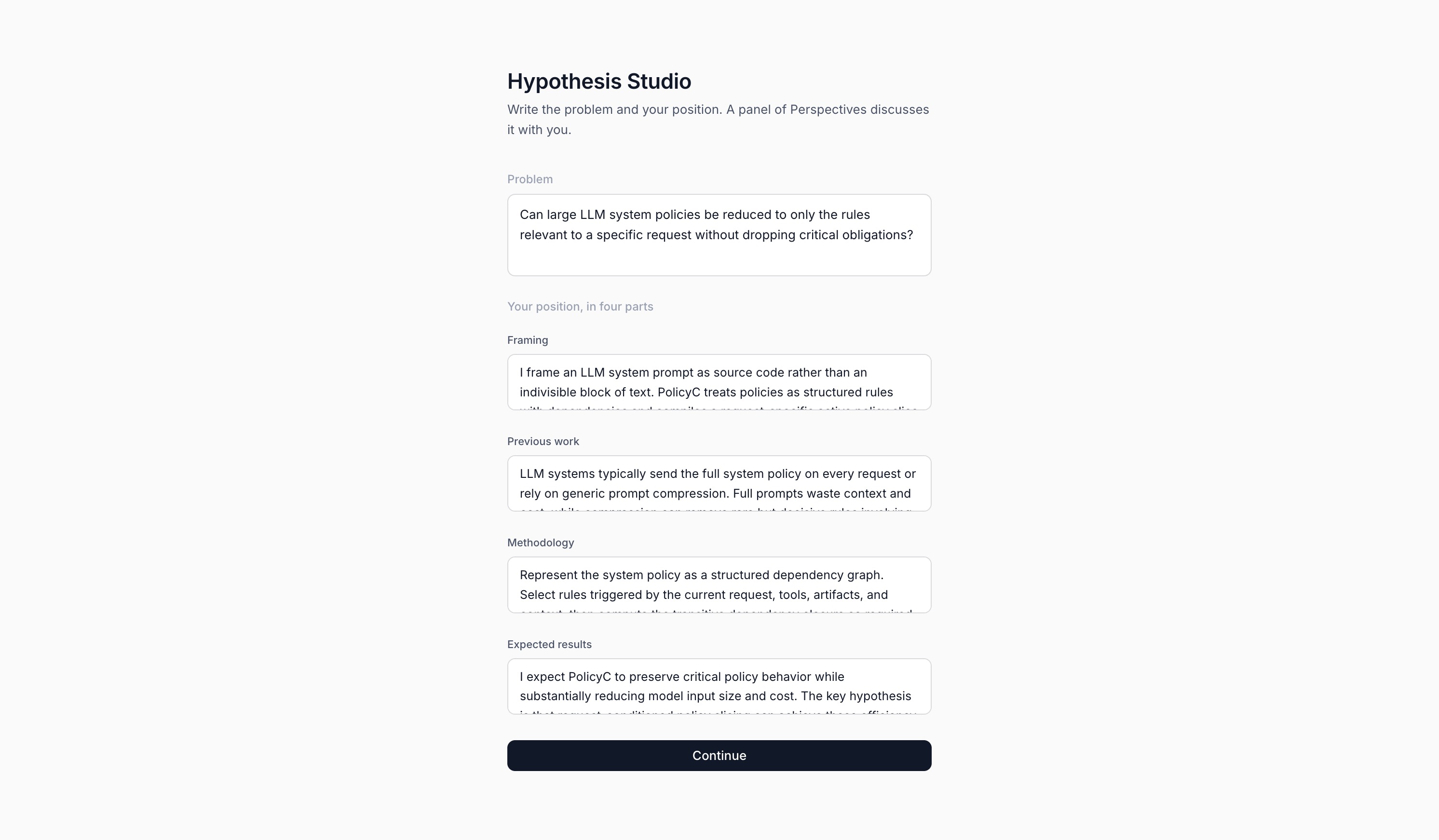}

        \vspace{3pt}
        \textbf{(a) Input}
    \end{minipage}
    \hfill
    \begin{minipage}[c]{0.64\textwidth}
        \centering
        \includegraphics[
            width=\linewidth
        ]{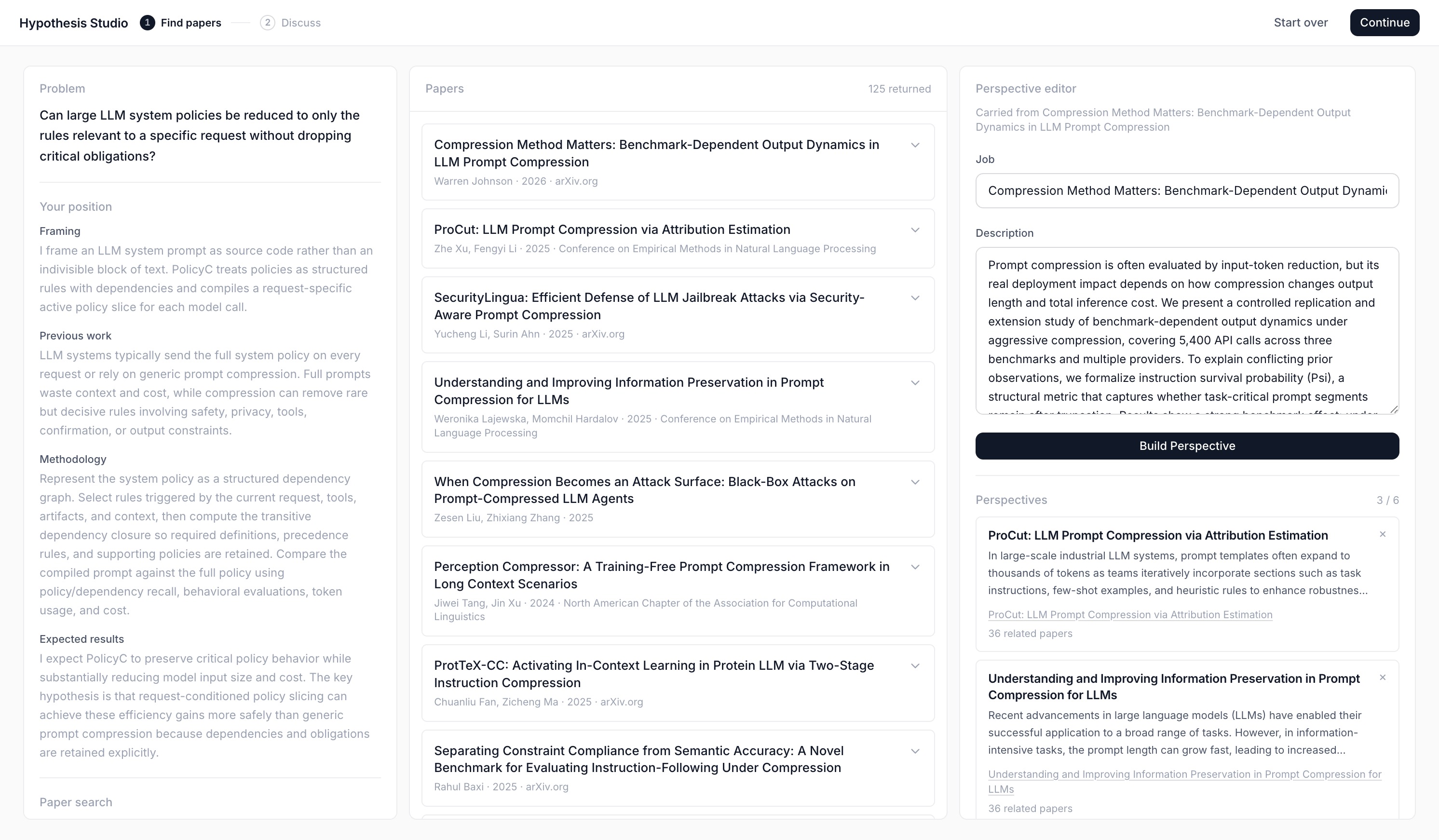}

        \vspace{2pt}
        \textbf{(b) Perspective configuration with papers}

        \vspace{8pt}

        \includegraphics[
            width=0.9\linewidth
        ]{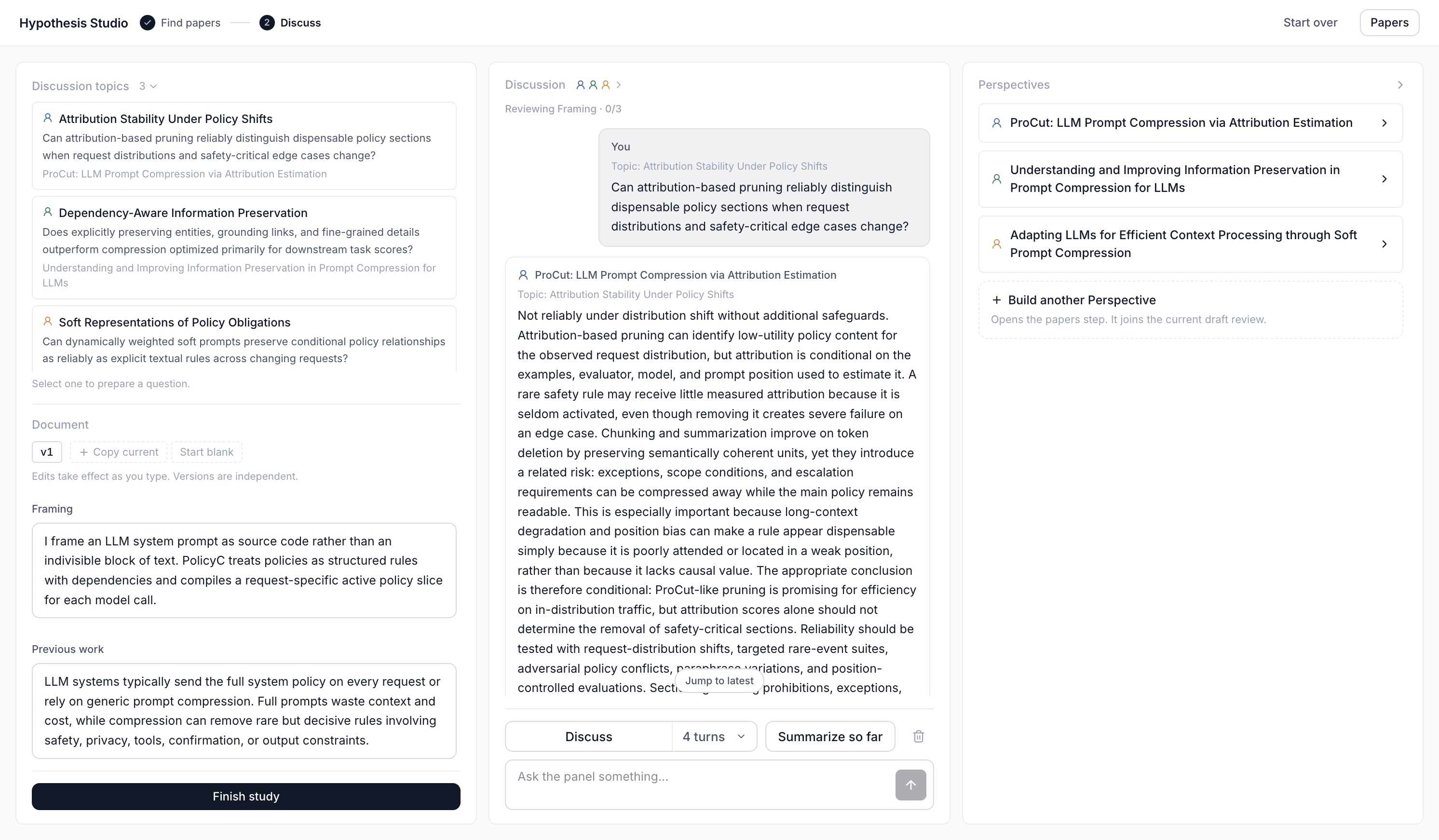}

        \vspace{2pt}
        \textbf{(c) Group-chat based deliberation with multiple agents}
    \end{minipage}

\caption{Baseline interface used in Study I. (a) \textit{Input.} Participants begin from a research problem and a four-part initial hypothesis. (b) \textit{Perspective configuration with papers.} Participants configure paper-grounded Perspectives by selecting retrieved papers and editing each Perspective's job and description before adding it to the panel. (c) \textit{Group-chat based deliberation with multiple agents.} Participants deliberate across three suggested topics with support for direct messages, configurable agent turns, adding or removing Perspectives, and constructing additional Perspectives during the discussion. Discussion summaries can be transferred into the four Document sections, whose versions are maintained independently.}
    \label{fig:baseline-interface}
\end{figure*}


\subsection{Codebook Development}
\label{sec:codebook-development}

To code participants' prompts, we drew on two studies of creative subprocesses:

\begin{itemize}
  \item \textbf{Boldt~\cite{boldt2019artistic}} (8): generation, selection, evaluation,
        exploration, synthesis, goal refinement, comparison to other creative
        works, application of domain-specific knowledge
  \item \textbf{Boldt and Kaufman~\cite{boldt2025creative}} (8): generation, elaboration,
        association, selection, evaluation, anchoring, metacognition, filler
  \item \textbf{Union} (13): generation, selection, evaluation, exploration,
        synthesis, goal refinement, comparison, domain knowledge, elaboration,
        association, anchoring, metacognition, filler\footnote{The last two codes from Boldt~\cite{boldt2019artistic} are shortened here and in the remainder of the paper.}
\end{itemize}

We adapted the code definitions to prompts written to an AI system during scientific hypothesis generation.

\subsection{Interview Questions}\label{app:interview}
 
\begin{itemize}
  \item Can you walk me through your overall experience developing your hypothesis in each session?
  \item How did you find the process of building perspectives and bringing them in and out of the discussion?
  \item Did you notice the perspectives changing over the session? If so, what did you make of that?
  \item Were there points where the session changed direction? What happened around those?
  \item What helped, and what got in the way, as you developed your research idea?
\end{itemize}

\subsection{Five Dimensions for Evaluating Hypotheses}\label{sec:evalqual}
We evaluated the quality of submitted hypotheses on the five dimensions below with the LLM judge (Claude Opus 5):

\begin{itemize}[leftmargin=0.25in]
    \item \textbf{Novelty}: the degree to which the hypothesis is not already entailed in previous works~\cite{si2024llmsnovelideas}.
    \item \textbf{Plausibility}: whether the hypothesis is consistent with established scientific principles and theories~\cite{kumbhar2025hypothesis}.
    \item \textbf{Significance}: the potential importance of the hypothesis if validated~\cite{yang2025moose}.
    \item \textbf{Testability}: whether the hypothesis can be practically tested with available techniques, equipment, and resources~\cite{kumbhar2025hypothesis}.
    \item \textbf{Evidence Support}: the extent to which the hypothesis is grounded in, or verifiable against, existing evidence~\cite{ke2025biodisco}.
\end{itemize}

\newcommand{\itemcell}[1]{\multicolumn{1}{@{}p{0.62\linewidth}@{}}{\hangindent=1em\hspace{1em}#1}}
\newcolumntype{N}{>{\raggedleft\arraybackslash}p{2.2em}}

\begin{table*}[t]
  \centering
  \footnotesize
  \setlength{\tabcolsep}{3pt}
  \caption{Post-task items rated for both conditions on a 7-point Likert
    scale: three NASA-TLX demand items, ten System Usability Scale items, and
    three items on divergent and convergent support. Study I compares \system{}
    with group-chat deliberation; Study II compares \system{} with a persona baseline that keeps fixed expertise profiles. (R): reverse-scored
    item. Each instrument is tested once, as an exact sign-permutation omnibus
    over its own items (Figure~\ref{fig:survey}); the item-level tests below are
    protected follow-ups within that instrument and are Bonferroni-corrected by
    the number of items in it ($m=3$, $10$, and $3$). Two-sided Wilcoxon
    signed-rank exact tests on within-participant pairs;
    $^{*}p_{\mathrm{adj}}<.05$, $^{**}p_{\mathrm{adj}}<.01$.}
  \Description{A table listing every survey item with baseline and
    PerspectEvolver means, standard deviations, and Bonferroni-corrected p
    values for Study I and Study II.}
  \label{tab:detail_results}
  \begin{tabularx}{\linewidth}{@{}>{\raggedright\arraybackslash}XNNNNrNNNNr@{}}
    \toprule
    & \multicolumn{5}{c}{Study I} & \multicolumn{5}{c}{Study II} \\
    \cmidrule(lr){2-6}\cmidrule(l){7-11}
    & \multicolumn{2}{c}{Baseline} & \multicolumn{2}{c}{\system{}} &
    & \multicolumn{2}{c}{Baseline} & \multicolumn{2}{c}{\system{}} & \\
    \cmidrule(lr){2-3}\cmidrule(lr){4-5}\cmidrule(lr){7-8}\cmidrule(lr){9-10}
    Item & \multicolumn{1}{c}{$M$} & \multicolumn{1}{c}{$SD$}
         & \multicolumn{1}{c}{$M$} & \multicolumn{1}{c}{$SD$} & $p_{\mathrm{adj}}$
         & \multicolumn{1}{c}{$M$} & \multicolumn{1}{c}{$SD$}
         & \multicolumn{1}{c}{$M$} & \multicolumn{1}{c}{$SD$} & $p_{\mathrm{adj}}$ \\
    \midrule
    \multicolumn{11}{l}{\textit{NASA-TLX}} \\
    \quad How mentally demanding was the task?  & 5.70 & 0.67 & 3.60 & 1.71 & .012$^{*}$ & 5.00 & 1.07 & 2.50 & 0.93 & .023$^{*}$ \\
    \quad How hard did you have to work to accomplish your level of performance?  & 4.30 & 1.70 & 2.00 & 0.94 & .023$^{*}$ & 5.50 & 1.07 & 3.12 & 1.13 & .047$^{*}$ \\
    \quad How insecure, discouraged, irritated, stressed, and annoyed were you?  & 4.10 & 1.52 & 2.90 & 1.45 & .398 & 4.50 & 0.93 & 3.88 & 0.99 & .656 \\
    \addlinespace
    \multicolumn{11}{l}{\textit{System Usability Scale}} \\
    \quad I think that I would like to use this system frequently & 3.40 & 1.78 & 6.00 & 0.67 & .078 & 4.88 & 1.46 & 5.88 & 0.83 & 1.000 \\
    \quad I found the system unnecessarily complex (R) & 3.80 & 1.75 & 3.30 & 1.95 & 1.000 & 4.25 & 1.49 & 2.75 & 1.28 & 1.000 \\
    \quad I thought the system was easy to use & 4.20 & 1.87 & 6.20 & 0.63 & .078 & 5.00 & 1.51 & 5.00 & 1.31 & 1.000 \\
    \quad I think that I would need the support of a technical person to be able to use this system (R) & 3.90 & 1.52 & 3.80 & 2.10 & 1.000 & 3.50 & 2.00 & 3.25 & 2.25 & 1.000 \\
    \quad I found the various functions in this system were well integrated & 3.60 & 1.35 & 6.10 & 0.57 & .039$^{*}$ & 5.50 & 1.41 & 6.25 & 0.71 & 1.000 \\
    \quad I thought there was too much inconsistency in this system (R) & 2.80 & 1.23 & 1.90 & 1.20 & .859 & 3.38 & 1.51 & 2.12 & 1.55 & .312 \\
    \quad I would imagine that most people would learn to use this system very quickly & 4.70 & 1.25 & 5.90 & 0.99 & .547 & 4.88 & 1.55 & 5.62 & 1.41 & 1.000 \\
    \quad I found the system very cumbersome to use (R) & 4.30 & 1.89 & 1.80 & 1.03 & .078 & 4.25 & 1.16 & 2.75 & 1.04 & 1.000 \\
    \quad I felt very confident using the system & 3.40 & 1.90 & 5.80 & 0.79 & .156 & 5.25 & 1.16 & 5.88 & 0.83 & 1.000 \\
    \quad I needed to learn a lot of things before I could get going with this system (R) & 4.20 & 1.62 & 2.60 & 1.71 & .625 & 3.88 & 1.55 & 3.75 & 1.91 & 1.000 \\
    \addlinespace
    \multicolumn{11}{l}{\textit{Divergent / convergent support}} \\
    \quad To what extent does this system extend the boundary of hypothesis generation by facilitating the exploration of multiple perspectives? & 2.60 & 0.97 & 6.20 & 0.63 & .006$^{**}$ & 3.62 & 1.41 & 6.50 & 0.76 & .047$^{*}$ \\
    \addlinespace[2pt]
    \quad To what extent does this system help narrow toward a promising direction by assisting in evaluating perspectives? & 2.70 & 0.95 & 5.80 & 0.79 & .012$^{*}$ & 3.50 & 1.20 & 6.38 & 0.74 & .023$^{*}$ \\
    \addlinespace[2pt]
    \quad To what extent does this system support iterative cycles of exploring a range of candidate hypotheses and narrowing to the promising ones? & 2.70 & 1.25 & 5.70 & 0.82 & .006$^{**}$ & 3.75 & 1.39 & 6.25 & 1.04 & .117 \\
    \bottomrule
  \end{tabularx}
\end{table*}

\subsection{Technical Details of \system}
\label{techdetails}

\system{} comprises Perspective Agents, the Deliberation Space, and the Deliberation Protocol.

\subsubsection{Perspective Agents}
\label{app:agents}

A \textbf{Perspective Agent} is a research collaborator defined by persistent Perspective state and shared generation modules.

\begin{itemize}[leftmargin=0.25in]
    \item \textbf{Role.} Develops ideas, addresses research questions, and distinguishes evidence from interpretation.

    \item \textbf{Perspective.} A scientific focus, \textit{Framing}, \textit{Position}, and \texttt{Perspective\allowbreak Fragment} for \textit{Scope}, \textit{Explanation}, \textit{Approach}, and \textit{Significance}.

    \item \textbf{Knowledge.} Source-linked papers, passages, and Literature Evidence.

    \item \textbf{Working Context.} The current Perspective, Investigation Brief, thread context, and researcher request.

    \item \textbf{Interaction History.} Prior Contributions, retrieved evidence, syntheses, and revisions.

    \item \textbf{Interaction Protocol.} Rules for participation and response within the Perspective Ensemble.

    \item \textbf{Model and Tools.} Language-model, retrieval, and reranking components.
\end{itemize}

\noindent\textit{Implementation.}
Agents share DSPy modules and load the latest Perspective before each action. \texttt{openai/gpt-6-luna} performs search planning, evidence extraction, Perspective naming, proposal generation, deliberation, direct replies, evidence requests, annotations, and local rewriting. \texttt{openai/gpt-6.1-terra} performs Perspective synthesis, Working Synthesis, Reflection, document revision, and follow-up generation.

\medskip
\noindent\textbf{Discovery and Formation.}
Semantic Scholar snippet search retrieves papers from Investigation Brief queries~\cite{kinney2023semantic}. Normalized SPECTER2 embeddings~\cite{singh2023scirepeval} are reduced with UMAP~\cite{mcinnes2018umap} and clustered with HDBSCAN~\cite{mcinnes2017hdbscan}, with a separate two-dimensional UMAP projection for the Literature Map. Representative papers are reranked with \texttt{voyageai/rerank-2.5}. Evidence extraction retains only Literature Evidence whose supporting quotation occurs verbatim in its mapped source passage. Perspective synthesis generates \textit{Framing}, \textit{Position}, and Perspective Fragments, and validation requires every nonempty field to reference valid Literature Evidence. Before deliberation, \texttt{voyageai/rerank-2.5-lite} reranks Literature Evidence from the Perspective and discussion for the current thread and researcher request.

\subsubsection{Deliberation Space}
\label{app:space}

\begin{itemize}[leftmargin=0.25in]
    \item \textbf{Investigation.} The research problem, literature corpus, Investigation Brief, selected Perspectives, and research artifacts.

    \item \textbf{Perspective Ensemble.} The researcher-selected Perspective Agents available to the Investigation.

    \item \textbf{Deliberative Thread.} A persistent discussion with its research question, Perspectives, Contributions, evidence requests, synthesis history, and origin references.
\end{itemize}

\noindent\textit{Implementation.}
The \texttt{Deliberation} coordinator stores discussion state by thread while Perspective state persists across threads. Thread references preserve branches from Proposals and prior discussions, while Contribution targets preserve replies. Researcher actions resume checkpointed LangGraph workflows, and follow-up questions create threads linked to their originating discussion and Working Synthesis.

\subsubsection{Deliberation Protocol}
\label{app:protocol}

The \textbf{Deliberation Protocol} governs turns, response targets, evidence requests, and synthesis.

\begin{itemize}[leftmargin=0.25in]
    \item \textbf{\texttt{DeliberationPolicy}.} Speaker and target selection and stopping conditions.

    \item \textbf{\texttt{DiscussionRound}.} A researcher-requested sequence of agent turns.

    \item \textbf{\texttt{TurnAction}.} One action with its Perspective, target, instruction, and optional \texttt{MoveType}.

    \item \textbf{\texttt{Contribution}.} An authored response with scientific statements, target, type, quotation, and evidence references.

    \item \textbf{\texttt{EvidenceRequest}.} An unresolved empirical question and literature query.
\end{itemize}

\noindent\textit{Implementation.}
Discussion rounds select speakers and targets until the requested turns complete or the exchange stops. An \texttt{EvidenceRequest} searches Perspective literature, the investigation corpus, and external literature when configured, then extracts source-linked Literature Evidence. A \texttt{WorkingSynthesis} uses Contributions, cited Literature Evidence, and evidence-request outcomes. The system extracts provenance-linked \texttt{DiscussionInputs} that distinguish empirical findings from scientific considerations. Reflection compares these inputs with each Perspective and returns \texttt{no\_change}, \texttt{update\_position}, or \texttt{update\_framing\_and\_position}; proposed changes retain their motivating inputs and previous content. Investigation Brief revisions and follow-up questions are generated separately from the Working Synthesis, with LangGraph pausing for researcher review before document changes are applied.

\begin{table*}[t]
\caption{Token use, model calls, latency, and estimated cost in Study~II. Token, call, and cost rows give the total across the eight sessions with the per-session mean\,$\pm$\,SD in parentheses; latency rows give the per-session median elapsed time, averaged over the eight participants. Generation covers the model calls that produce perspectives, discussion turns, syntheses, and document revisions; reranking covers the retrieval stage. Cost reflects recorded amounts for the models used at the time of the study and excludes judge evaluation, literature search, and embedding. Two-sided Wilcoxon signed-rank exact tests on within-participant pairs, with matched-pairs rank-biserial correlation as the effect size ($^{*}p < .05$).}
\label{tab:cost}
\small
\begin{tabular}{lrrrr}
\toprule
 & \system{} & Baseline & $p$ & $r$ \\
\midrule
\multicolumn{5}{l}{\textit{Tokens}} \\
\quad Generation, input     & 2,579,679 (322,460\,$\pm$\,103,796) & 2,239,369 (279,921\,$\pm$\,100,698) & .461 & $+$.33 \\
\quad Generation, output    & 335,358 (41,920\,$\pm$\,10,750) & 286,984 (35,873\,$\pm$\,8,567) & .148 & $+$.61 \\
\quad Reranking             & 1,343,556 (167,944\,$\pm$\,114,468) & 1,337,281 (167,160\,$\pm$\,131,310) & 1.000 & $+$.00 \\
\quad Total                 & 4,258,593 (532,324\,$\pm$\,160,530) & 3,863,634 (482,954\,$\pm$\,210,947) & .383 & $+$.39 \\
\addlinespace[3pt]
\multicolumn{5}{l}{\textit{Calls}} \\
\quad Generation            & 777 (97\,$\pm$\,28) & 611 (76\,$\pm$\,16) & .148 & $+$.61 \\
\quad Reranking             & 140 (18\,$\pm$\,5) & 146 (18\,$\pm$\,7) & .711 & $-$.17 \\
\quad Tool                  & 134 (17\,$\pm$\,8) & 190 (24\,$\pm$\,11) & .156 & $-$.64 \\
\addlinespace[3pt]
\multicolumn{5}{l}{\textit{Latency (s)}} \\
\quad Perspective formation & 109.1\,$\pm$\,7.9 & 107.4\,$\pm$\,6.4 & .844 & $+$.11 \\
\quad Deliberation round    & 45.5\,$\pm$\,5.0 & 43.0\,$\pm$\,2.1 & .078 & $+$.72 \\
\quad Synthesis             & 89.0\,$\pm$\,29.6 & 61.3\,$\pm$\,20.8 & .016$^{*}$ & $+$.94 \\
\quad Direct reply          & 15.5\,$\pm$\,8.8 & 14.5\,$\pm$\,7.4 & .945 & $+$.06 \\
\addlinespace[3pt]
\multicolumn{5}{l}{\textit{Cost}} \\
\quad Estimated (USD)       & 1.42 (0.178\,$\pm$\,0.054) & 1.09 (0.137\,$\pm$\,0.045) & .148 & $+$.61 \\
\bottomrule
\end{tabular}
\end{table*}

\end{document}